\documentclass{article} 
\usepackage{iclr2027_conference,times}

\usepackage{amsmath,amsfonts,bm}

\def\eqref#1{equation~\ref{#1}}

\def\1{\bm{1}}

\DeclareMathAlphabet{\mathsfit}{\encodingdefault}{\sfdefault}{m}{sl}
\SetMathAlphabet{\mathsfit}{bold}{\encodingdefault}{\sfdefault}{bx}{n}

\usepackage{graphicx}
\usepackage{hyperref}
\usepackage{amsmath}
\usepackage{amssymb}
\usepackage{amsthm}
\usepackage{booktabs}
\usepackage{multirow}
\usepackage{makecell}
\usepackage{url}
\usepackage{xcolor}
\usepackage{xspace}

\newcommand{\attack}{\textsc{CrossWeight}\xspace}

\newtheorem{lemma}{Lemma}

\newtheorem{theorem}{Theorem}

\title{When Secrets Reveal Themselves: Vulnerabilities of Covariant Transformations in Private LLM Inference and a Low-rank Remedy}

\author{
  Yujie Gu, Guang Li, Zehan Zhao, Shuai Gao, and Richeng Jin\\
  Zhejiang University
}

\iclrfinalcopy

\begin{document}
\maketitle
\lhead{}
\renewcommand{\headrulewidth}{0pt}

\begin{abstract}

Covariant transformations provide an efficient approach to privacy-preserving large language model (LLM) inference by applying secret transformations to private inputs and intermediate representations for privacy protection, while correspondingly transforming the model weights to preserve the original plaintext computation. However, preserving the plaintext computation through gated feed-forward networks (FFNs) and residual connections imposes common structural constraints on existing covariant transformation schemes. With the proposed \textsc{CrossWeight}, we show that these constraints make it possible to derive an invariant by composing transformed FFN weights, enabling recovery of the secret transformations and then the reconstruction of the private inputs. Across multiple covariant transformation schemes and model architectures, \textsc{CrossWeight} achieves text-token recovery rates approaching $100\%$, revealing a critical privacy vulnerability.
To mitigate this, we further explore an \emph{irreversible transformation} mechanism based on trainable low-rank transformations, together with an attack-aware objective to improve empirical privacy and teacher--student distillation to preserve model utility. Extensive experiments demonstrate that the proposed method substantially reduces the effectiveness of \textsc{CrossWeight} and existing attacks while achieving a favorable empirical privacy--utility trade-off.

\end{abstract}

\section{Introduction}
\label{sec:introduction}

Cloud-hosted large language models (LLMs) provide powerful inference
capabilities without requiring users to maintain expensive local
infrastructure \citep{sheng2023flexgen,kwon2023pagedattention}. However, this centralized paradigm requires users to
send prompts to a remote service provider. Such prompts may contain
names, addresses, medical records, financial records, or
trade secrets, leading to critical privacy risks \citep{puma2023,tong2025inferdpt}.

Existing private-inference techniques make different trade-offs among
security, utility, and efficiency. Cryptographic protocols based on homomorphic encryption (HE), secure multiparty computation (MPC), or hybrid constructions provide rigorous confidentiality guarantees, but incur substantial computation and communication overhead, limiting their practical deployment for large-scale LLM inference~\citep{cheon2017ckks,puma2023,bumblebee2025,thor2024,blb2025}. Differentially private mechanisms instead perturb
tokens or intermediate representations before transmission
\citep{santext2021,dpforward2023,mai2024split}. While avoiding the excessive computational overhead of cryptographic protocols, such perturbations inevitably distort task-relevant information to achieve privacy, resulting in pronounced utility degradation.

\begin{figure}
    \centering
    \includegraphics[width=\linewidth]{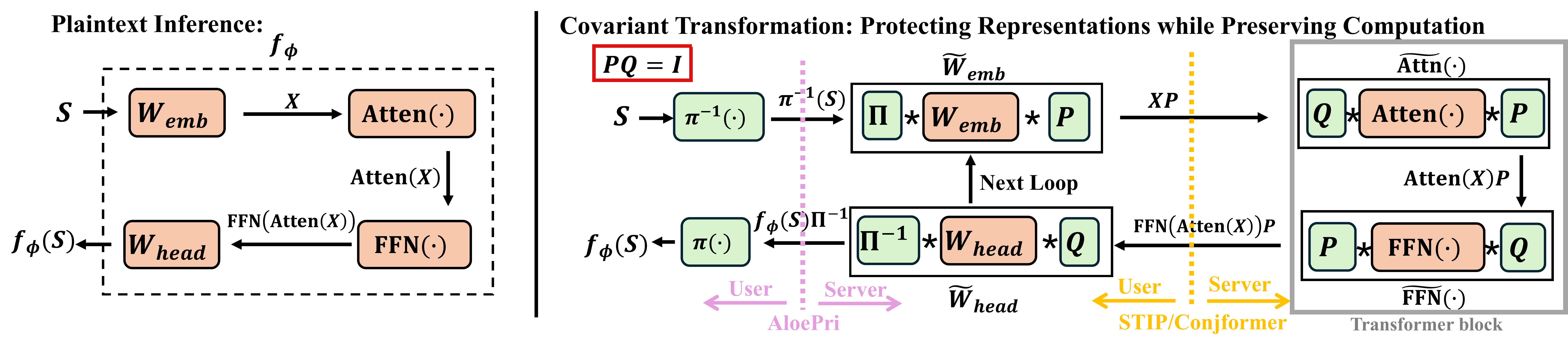}
    \vspace{-0.2in}
    \caption{Illustration of covariant transformation-based private LLM inference.}
    \label{fig:frame}
    \vspace{-0.2in}
\end{figure}

Covariant transformation offers an efficient approach to privacy-preserving
LLM inference in terms of both computational efficiency and model utility.
Its core idea is to jointly transform private inputs,
intermediate representations, and the corresponding model weights using
secret transformations, thereby concealing the plaintext inputs and
intermediate representations from the inference server while preserving the
underlying plaintext computation.
As illustrated in Figure~\ref{fig:frame}, for a generic linear mapping with input $X$ and weight $W$, the server observes only their transformed counterparts, $\widetilde X=XP_{\mathrm{in}}$ and $\widetilde W=Q_{\mathrm{in}}WP_{\mathrm{out}}$. Here, $P_{\mathrm{in}}$, $Q_{\mathrm{in}}$, and $P_{\mathrm{out}}$ are kept secret from the server. Specifically, $P_{\mathrm{in}}$ and $Q_{\mathrm{in}}$ form paired transformations satisfying $P_{\mathrm{in}}Q_{\mathrm{in}}=I$. This property ensures that $\widetilde X\widetilde W=XWP_{\mathrm{out}}$, preserving the original computation up to the output-side transformation $P_{\mathrm{out}}$. Crucially, even when the plaintext weight $W$ is known, the two-sided form $\widetilde W=Q_{\mathrm{in}}WP_{\mathrm{out}}$ prevents the server from directly isolating the secret transformations, thereby protecting the privacy of $X$. 
By chaining such transformations across adjacent modules, the forward pass
can proceed entirely over transformed representations without directly
exposing their plaintext counterparts. 
Representative methods instantiate such transformations differently:
STIP~\citep{stip2026} primarily employs permutation transformations,
\textsc{ConjFormer}~\citep{conjformer2026} uses orthogonal transformations,
whereas AloePri~\citep{aloepri2026} combines multiple transformation structures,
including permutations, expansion--contraction transformations, and random
scalings, across different model components. Moreover, unlike STIP and
\textsc{ConjFormer}, which transmit transformed representations to the server,
AloePri applies a vocabulary-level permutation and transmits permuted token
indices, a design intended for practical LLM-as-a-Service (LLMaaS) deployment, as illustrated in Figure \ref{fig:frame}. More details are provided in the Related Work section in Appendix \ref{related_work}.
These schemes offer substantially lower overhead than cryptographic approaches and have demonstrated strong empirical robustness against existing input reconstruction attacks \citep{kugler2021invbert,morris2023text,aloepri2026} while maintaining model utility. Particularly, AloePri has been integrated into industrial applications as suggested in \citet{aloepri2026}.

In this work, we demonstrate that existing covariant transformation schemes
remain vulnerable because preserving gated feed-forward network (FFN) and
residual computations imposes strong constraints on the admissible
transformations. Specifically, nonlinear activations and Hadamard gating
restrict FFN intermediate transformations to permutations and diagonal
scalings, while residual connections require paired transformations across
residual-connected branches. These structural constraints induce exploitable
relations among the transformed model weights.
To exploit this common structural weakness, we unify STIP,
\textsc{ConjFormer}, and AloePri under a common FFN transformation framework.
We show that composing the transformed up and down projection weights in FFN yields
an invariant. Under the known-reference-model setting adopted in~\citep{aloepri2026},
this invariant enables recovery of the secret FFN transformation, which is
then used to recover the input transformation and ultimately the private input. We explore this insight
in \attack, a two-stage attack that reconstructs private prompts with
text-token recovery rates approaching $100\%$ across the aforementioned covariant
transformation schemes with various model architectures, revealing a critical
vulnerability in existing covariant transformation-based private inference
schemes.
To mitigate this vulnerability, we further propose an \emph{irreversible
transformation} mechanism based on trainable low-rank transformations, such
that composing the transformed weights no longer yields the invariant exploited
by \attack. We further introduce an attack-aware objective to hinder input
reconstruction, together with teacher--student distillation to preserve model
utility.

Our main contributions are summarized as follows:
\begin{itemize}

\item We reveal a critical privacy vulnerability shared by existing covariant 
transformation-based private LLM inference
schemes. By unifying STIP, \textsc{ConjFormer}, and AloePri under a common
FFN transformation framework, we show that the constraints required to preserve
gated FFN and residual computation induce exploitable relations among
transformed weights. Building on this, we develop \attack, which
recovers the input-side transformation and reconstructs the private prompt.

\item We further propose an irreversible transformation mechanism that breaks the
relations exploited by \attack. The mechanism replaces the original
transformations with trainable low-rank transformations and combines an
attack-aware objective with teacher--student distillation to hinder prompt
reconstruction while mitigating utility degradation.

\item Extensive experiments across multiple LLMs and covariant transformation schemes show
that \attack achieves near-perfect prompt reconstruction, with text-token
recovery rates reaching $100\%$. The proposed irreversible transformation mechanism
substantially reduces reconstruction success while providing a more favorable empirical
privacy--utility trade-off than existing privacy-preserving LLM inference baselines.

\end{itemize}

\section{Preliminaries and Threat Model}
\label{sec:threat}

\begin{figure}[t]
    \centering
    \includegraphics[width=0.95\linewidth]{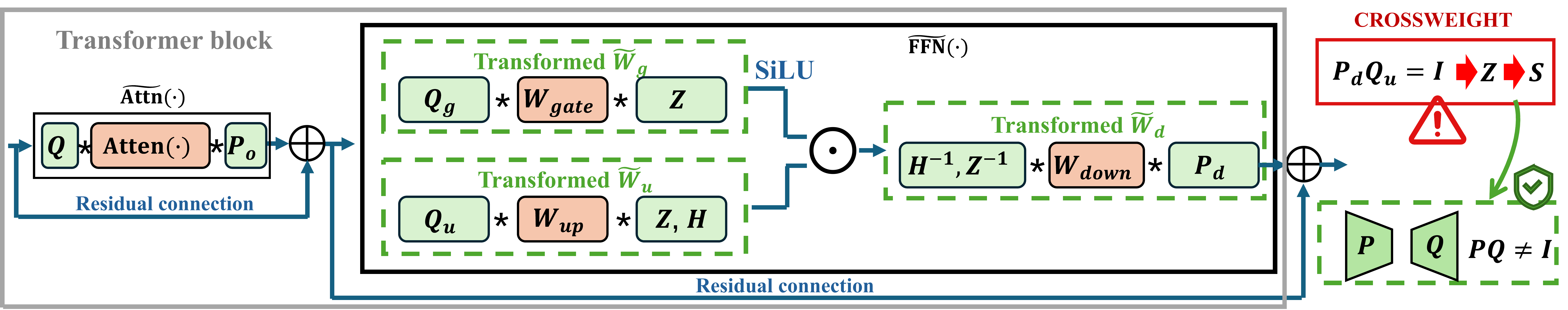}
    \vspace{-0.1in}
    \caption{Illustration of the FFN transformation and its structural vulnerability.}
    \label{fig:ffn}
    \vspace{-0.2in}
\end{figure}

\subsection{Model and Notation}
\label{sec:model-notation}

We consider a Transformer language model with vocabulary size $n$, hidden
dimension $d$, and FFN intermediate dimension $m$. 
Throughout the paper, symbols with a tilde denote transformed model weights or intermediate representations.
For a token sequence $S$ of length $s$, we denote its
intermediate representations by $X\in\mathbb{R}^{s\times d}$. For clarity, we focus on a single Transformer layer in the problem formulation and omit the layer index unless otherwise stated.

Modern LLMs commonly employ gated FFNs
\citep{shazeer2020glu,grattafiori2024llama3,yang2025qwen3},
with gate, up, and down projection matrices
$W_g,W_u\in\mathbb{R}^{d\times m}$ and
$W_d\in\mathbb{R}^{m\times d}$. The FFN computation is given by
\begin{equation}
\operatorname{FFN}(X)
=
\left(
\sigma(XW_g)\odot XW_u
\right)W_d,
\label{eq:ffn}
\end{equation}
where $\odot$ denotes the Hadamard product and $\sigma(\cdot)$ is an
element-wise activation function, such as SiLU, GELU, or ReLU.

\subsection{A Unified Formulation of FFN Transformation}
\label{sec:structured-obfuscation}

The FFN transformation mechanisms used by existing schemes can be expressed in
a unified form, as illustrated in
Figure~\ref{fig:ffn}. First, we define $(P,Q)$ a \emph{compatible transformation pair} if
\begin{equation}
P\in\mathbb{R}^{d\times d'},
\qquad
Q\in\mathbb{R}^{d'\times d},
\qquad
PQ=I_d,
\label{eq}
\end{equation}
where $P$ and $Q$ are referred to as the key matrix and inverse key matrix,
respectively. When $d'=d$, this covers permutation and orthogonal matrices;
when $d'>d$, it further accommodates rectangular expansion matrices and
their right inverses.
Let $Z\in\{0,1\}^{m\times m}$ be a permutation matrix and
$H=\operatorname{Diag}(h_1,\ldots,h_m)$, with $h_j\neq0$, an invertible
diagonal scaling matrix. Using subscripts to distinguish key matrices
associated with different FFN projections, the transformed weights of FFN can be expressed in the unified form
\begin{align}
    \widetilde W_g
    &=
    Q_gW_gZ, \quad
    \widetilde W_u
    =
    Q_uW_uHZ, \quad
    \widetilde W_d
    =
    Z^{-1}H^{-1}W_dP_d.
\label{eq:obf-down}
\end{align}
This formulation subsumes existing schemes: STIP~\citep{stip2026}
instantiates the $P/Q$ matrices as permutations with $H=I_m$;
\textsc{ConjFormer}~\citep{conjformer2026} uses square orthogonal matrices
with $H=I_m$; and AloePri~\citep{aloepri2026} uses rectangular expansion
matrices and their right inverses with $d'>d$, together with a random
scaling matrix $H$.

In the formulation, $Q_g$ and $Q_u$ cancel the incoming transformation
from the preceding module to preserve the underlying plaintext gate and up computations,
while $P_d$ transforms the FFN output to keep it protected.
Consider a transformed FFN input $XP_o$, where $X$ is the plaintext output
of the preceding attention module and $P_o$ is the transformation applied to protect
it, as illustrated in Figure~\ref{fig:ffn}. Preserving the gate and up
computations requires $(P_o,Q_g)$ and $(P_o,Q_u)$ to form compatible
transformation pairs, i.e.,
$P_oQ_g=P_oQ_u=I_d$, so that
$XP_oQ_gW_g=XW_g$ and $XP_oQ_uW_u=XW_u$.
Similarly, $P_d$ transforms the FFN output and forms a compatible
transformation pair with the corresponding input-side transformation of the
succeeding module.

The FFN intermediate representations must also remain transformed to protect privacy. 
At a high level, the element-wise
nonlinear activation prevents arbitrary cross-coordinate mixing in the gate
branch, restricting its transformation to a permutation $Z$. The subsequent
Hadamard product further requires the gate and up branches to preserve the
same coordinate correspondence, forcing the up branch to use the same
permutation $Z$. Since the Hadamard product acts coordinate-wise, the up
branch may additionally apply an invertible diagonal scaling $H$, which is
canceled by $H^{-1}$ before the down projection. Hence, the admissible
FFN-intermediate transformations take the form in
Eq.~(\ref{eq:obf-down}). A formal necessity proof is provided in
Appendix~\ref{app:ffn-constraint}.
We then obtain
\begin{equation}
\begin{aligned}
\widetilde{\text{FFN}}(XP_o)=
\left(
    \sigma(XP_o\widetilde W_g)
    \odot
    XP_o\widetilde W_u
\right)\widetilde W_d
&=
\left(
    \sigma(XW_gZ)
    \odot
    XW_uHZ
\right)
Z^{-1}H^{-1}W_dP_d
\\
&=
\left(
    \sigma(XW_g)
    \odot
    XW_u
\right)W_dP_d
=
\operatorname{FFN}(X)P_d.
\end{aligned}
\label{eq:obfuscated-ffn-equivalence}
\end{equation}
Thus, the transformed FFN exactly preserves the plaintext FFN computation,
while its output remains transformed by $P_d$.

\paragraph{Residual-induced compatibility.}
The residual connection further constrains the key matrices applied at the FFN
input and output. Specifically, the transformed input $XP_o$ is added directly
to the transformed FFN output $\operatorname{FFN}(X)P_d$, as in Figure \ref{fig:frame}. For STIP and
\textsc{ConjFormer}, where $P_o$ and $P_d$ are square and invertible,
preserving the residual addition requires $P_d=P_o$, so that
\(
XP_o+\operatorname{FFN}(X)P_d
=
\bigl(X+\operatorname{FFN}(X)\bigr)P_o.
\)
Since $P_oQ_u=I_d$, we therefore have $P_dQ_u=I_d$.

For AloePri, $P_o$ and $P_d$ need not be identical because the key matrices
are rectangular. Instead, AloePri adopts a stronger cross-pair compatibility
condition: any key matrix $P$ and inverse key matrix $Q$ satisfy
$PQ=I_d$, as detailed in Appendix~\ref{app:aloepri-key-compatibility}.
Therefore, since $P_d$ is a key matrix and $Q_u$ is an inverse key matrix,
AloePri also requires
\(
P_dQ_u=I_d.
\)


\subsection{Threat Model}
\label{sec:threat-model}

We consider an honest-but-curious inference server that faithfully follows the
prescribed protocol but attempts to recover the user's plaintext prompt from
the transformed model weights and intermediate representations available
during inference. The secret transformation of model weights is performed outside the inference server,
either locally by the user or by a trusted third party, and only the resulting
transformed checkpoint is deployed on the server.
We focus on the \emph{known-reference-model} setting, where the adversary knows
the model architecture, the deployed transformed checkpoint, and the
corresponding plaintext checkpoint from which it is derived. This setting is
particularly relevant to public or open-weight LLMs, as considered in
AloePri~\citep{aloepri2026}. The adversary does \emph{not} know the secret transformations and does not require paired plaintext--transformed prompts.

\section{\attack: Input Leakage from Cross-Weight Composition}
\label{sec:attack}



\attack reconstructs the private prompt in two stages.
\textbf{Stage I} composes the transformed down and up projection weights to
cancel the compatible key matrices $P_d$ and $Q_u$, removes the diagonal
scaling $H$ using the scale-canceling symmetric product, and recovers the FFN
permutation $Z$ in Eq. (\ref{eq:obf-down}) by row matching. \textbf{Stage II} uses $Z$ to recover the
scheme-specific input transformation and ultimately reconstruct the private prompt.

\subsection{Stage I: Breaking the FFN transformation}
\label{sec:stage1}

\paragraph{Step 1: Cross-weight composition.}
Since each transformed FFN weight in Eq.~(\ref{eq:obf-down}) contains multiple
unknown matrices on both sides, directly
isolating these matrices from an individual weight is difficult. We therefore exploit the relation of a compatible key pair,
$PQ=I_d$, which allows the paired key matrices to cancel under composition. Specifically, we construct the plaintext cross-weight composition
$M:=W_dW_u$ and its transformed counterpart
$B:=\widetilde W_d\widetilde W_u$. Using Eq.~(\ref{eq:obf-down}) and $P_dQ_u=I_d$, we obtain
\begin{equation}
B
=
Z^{-1}H^{-1}W_dP_dQ_uW_uHZ
=
Z^{-1}H^{-1}MHZ.
\label{eq:B}
\end{equation}
Thus, the cross-weight composition cancels $P_d$ and $Q_u$. Under the \emph{known-reference-model} setting, this leaves only the permutation $Z$ and diagonal scaling $H$ between the known products $B$ and $M$.

\paragraph{Step 2: Scale-canceling symmetric product.}
We next eliminate the diagonal scaling matrices $H$ and $H^{-1}$ in
Eq.~(\ref{eq:B}). For any $A\in\mathbb{R}^{m\times m}$, we define the
scale-canceling symmetric product
\begin{equation}
    \mathcal{I}(A):=A\odot A^{\top},
    \qquad
    [\mathcal{I}(A)]_{ij}=A_{ij}A_{ji}.
\end{equation}

\begin{lemma}
\label{lem:scale-cancel}
If
$B=Z^{-1}H^{-1}MHZ$, where
$Z$ is a permutation matrix and $H$ is an invertible diagonal matrix,
then
\(
\mathcal{I}(B)=Z^{-1}\mathcal{I}(M)Z.
\)
\end{lemma}

The proof is given in Appendix~\ref{app:proof-scale-cancel}.
By Lemma~\ref{lem:scale-cancel}, the symmetric product exactly eliminates
the diagonal scaling $H$, leaving known $\mathcal{I}(B)$ and $\mathcal{I}(M)$
related only by the permutation matrix $Z$.

\paragraph{Step 3: FFN permutation $Z$ recovery.}
Let $\operatorname{RowSort}(A)$ sort the entries of each row of $A$ in ascending numerical order.
Applying it to
$\mathcal I(B)=Z^{-1}\mathcal I(M)Z$, the right multiplication by the
permutation matrix $Z$ only permutes entries within each row and is therefore
removed by row-wise sorting, whereas the left multiplication by the
permutation matrix $Z^{-1}$ permutes entire rows and is preserved.
Specifically, define
\(
\operatorname{Sig}(A):=\operatorname{RowSort}(\mathcal I(A)),
S_M:=\operatorname{Sig}(M),
S_B:=\operatorname{Sig}(B).
\)
Then,
\begin{equation}
S_B
=
\operatorname{RowSort}\!\left(
Z^{-1}\mathcal I(M)Z
\right) 
=
Z^{-1}\operatorname{RowSort}\!\left(\mathcal I(M)\right)
=
Z^{-1}S_M.
\label{eq:signature-permutation}
\end{equation}
Thus, recovering $Z^{-1}$ reduces to row matching between $S_B$ and $S_M$.

For each row $a$ of $S_B$ and row $i$ of $S_M$, we define the matching cost as
\(
D^{\mathrm{ffn}}_{a,i}
:=
d\!\left(
(S_B)_{a,:},(S_M)_{i,:}
\right),
\)
where $d(\cdot,\cdot)$ denotes a row-wise distance measure, i.e., the mean squared error (MSE) or the cosine
distance.
We then solve the one-to-one row-matching problem
\begin{equation}
\widehat{\tau}
=
\arg\min_{\tau}
\sum_{a=1}^{m}
D^{\mathrm{ffn}}_{a,\tau(a)},
\label{eq:ffn-assignment}
\end{equation}
where $\widehat{\tau}(a)=i$ indicates that row $a$ of $S_B$ is matched to row $i$ of $S_M$. In practice, we use nearest-neighbor search as an efficient
approximation to this assignment.
The recovered permutation matrix is therefore given by
\(
(\widehat Z^{-1})_{a,i}
=
\begin{cases}
1, & i=\widehat{\tau}(a),\\
0, & \text{otherwise}.
\end{cases}
\)
This recovers the permutation matrix $Z$ used in the FFN transformation,
completing Stage~I of \attack.


\subsection{Stage II: Recovering the Input Transformation}
\label{sec:stage2}
We then recover the scheme-specific input transformation below. Since there exists
$\widetilde W_g=Q_gW_gZ$ in Eq.~(\ref{eq:obf-down}), once Stage~I recovers
$\widehat Z^{-1}=Z^{-1}$, we have
$\widetilde W_g\widehat Z^{-1}=Q_gW_g$.
If $W_g$ has full row rank, then $W_gW_g^\dagger=I_d$, and the inverse key
matrix $Q_g$ in gate projection can be recovered as
\begin{equation}
    \widehat Q_g
    =
    \widetilde W_g
    \widehat Z^{-1}
    W_g^\dagger
    =
    Q_g.
\label{eq:recover-qg}
\end{equation}



\paragraph{STIP and \textsc{ConjFormer}.}
For both schemes, the embedding layer is placed on the user side, and input
transformation is applied to the plaintext token embeddings before they are
exposed to the server, as shown in Figure~\ref{fig:frame}. We
denote the plaintext token embeddings by $X_e$ and the corresponding
transformed embeddings observed by the server by $\widetilde X_e$.

For STIP, the token embeddings are transformed by a permutation matrix
$P_{\mathrm{in}}$, such that
$\widetilde X_e=X_eP_{\mathrm{in}}$; for \textsc{ConjFormer}, they are
transformed by an orthogonal matrix $U$, such that
$\widetilde X_e=X_eU$. In both schemes, preserving the underlying plaintext computation
requires the input transformation to form a compatible key pair with $Q_g$,
i.e., $P_{\mathrm{in}}Q_g=I_d$ for STIP and $UQ_g=I_d$ for
\textsc{ConjFormer}; see Appendix~\ref{app:input_obfuscation} for a detailed discussion. Hence,
$Q_g=P_{\mathrm{in}}^{-1}$ in STIP and $Q_g=U^{-1}$ in
\textsc{ConjFormer}. Recovering $Q_g$ via Eq.~(\ref{eq:recover-qg})
therefore reveals the corresponding input transformation, and the server
can recover the private token embeddings as
$\widehat X_e=\widetilde X_e\widehat Q_g$. The recovered embeddings can then
be matched against the plaintext embedding matrix to identify the private
tokens.

\paragraph{AloePri.}
AloePri instead transformed the input at the vocabulary level. Let
$\pi:[n]\rightarrow[n]$ denote a secret vocabulary permutation. The client
transmits the permuted token indices $\pi^{-1}(S)$, while the server stores
the transformed embedding matrix
$\widetilde W_e=\Pi W_e^\star P_e$, where
$W_e^\star=W_e+\alpha_e\mathcal{E}$ is the perturbed embedding matrix,
$\mathcal{E}\sim\mathcal{N}(0,\sigma_e^2I_n\otimes I_d)$, $\sigma_e$ is the standard variation of $W_e$,
$P_e\in\mathbb{R}^{d\times d'}$ is the key matrix applied to the embedding
output and forms a compatible key pair with $Q_g$, satisfying
$P_eQ_g=I_d$ as described in Section~\ref{sec:structured-obfuscation}, and
$\Pi\in\{0,1\}^{n\times n}$ is the permutation matrix defined by
$\Pi_{\pi^{-1}(i),i}=1$.
To reconstruct the private token sequence $S$ from the observed indices
$\pi^{-1}(S)$, it suffices to recover $\pi$, or equivalently $\Pi$.

We then exploit the compatibility relation $P_eQ_g=I_d$ to eliminate $P_e$
through composition by constructing
$\widehat C:=\widetilde W_e\widetilde W_g\widehat Z^{-1}$.
Under exact Stage-I recovery, $\widehat Z^{-1}=Z^{-1}$, yielding
    $\widehat C
    =
    \Pi W_e^\star P_eQ_gW_g
    =
    \Pi W_e^\star W_g$.
Let $C_0:=W_eW_g$, when $\alpha_e=0$, we have
$W_e^\star=W_e$ and hence $\widehat C=\Pi C_0$. Therefore, the rows of
$\widehat C$ are a permutation of the rows of $C_0$, and recovering $\Pi$
reduces to one-to-one row matching between the two matrices using the same
assignment as in Eq.~(\ref{eq:ffn-assignment}), with
$D_{a,i}^{\mathrm{vocab}}
:=
m^{-1}\bigl\|(\widehat C)_{a,:}-(C_0)_{i,:}\bigr\|_2^2$.
With embedding perturbation and imperfect Stage-I recovery, let
$R:=Z\widehat Z^{-1}$, then
    $\widehat C
    =
    \Pi C_0
    +
    \Pi C_0(R-I_m)
    +
    \alpha_e\Pi\mathcal{E}W_gR$,
where the last two terms capture Stage-I recovery error and embedding
perturbation $\mathcal{E}$, respectively. The same row-matching procedure can
therefore recover $\Pi$ provided these perturbations preserve the correct row
correspondences. Once $\Pi$ is recovered, $\pi$ is known and $S$ follows by
applying $\pi$ to the observed indices $\pi^{-1}(S)$.

\section{Private LLM Inference with Irreversible Transformation}
\label{sec:privacy-framework}


Section~\ref{sec:attack} shows that the compatible key pairs required to
preserve inference satisfy $PQ=I_d$ and therefore cancel under
cross-weight composition, enabling recovery of the permutation matrix in FFN. To eliminate this vulnerability, we build on AloePri, whose
token-index-based design is better suited to practical LLMaaS deployment \citep{aloepri2026},
and introduce three components: (i) low-rank transformations that prevent the
cancellation exploited in Stage~I of \attack; (ii) an attack-aware objective
that makes the Stage-II vocabulary row matching less reliable; and
(iii) teacher--student distillation that mitigates the resulting utility degradation.

Specifically, we replace each compatible transformation pair $(P,Q)$ with a
trainable low-rank transformation pair
$\check P\in\mathbb{R}^{d\times r}$ and
$\check Q\in\mathbb{R}^{r\times d}$, where $r<d$. 
The attack-aware and distillation objectives further jointly optimize these
low-rank transformation matrices to reduce prompt-recovery success while
preserving model utility. This optimization can be performed offline by the user, after which only the resulting transformed checkpoint is
deployed to the inference server. Details of the overall framework are provided
in Figure~\ref{fig:full-framework} in Appendix~\ref{app:framework-details}.


\subsection{Irreversible Low-Rank Transformation}
\label{sec:low-rank-obfuscation}

For the compatible key pair $(P_d,Q_u)$ exploited in Stage~I, we replace it
with the corresponding low-rank transformation pair
$(\check P_d,\check Q_u)$. Since
$\operatorname{rank}(\check P_d\check Q_u)\le r<d$, we have
$\check P_d\check Q_u\neq I_d$. Therefore, unlike the original compatible
key pair, the low-rank transformation pair cannot cancel exactly under
cross-weight composition.

Specifically, for each FFN layer, we construct the transformed down and up
projection weights as
\begin{equation}
    \widetilde W_d
    =
    Z^{-1}H^{-1}W_d\check P_d,
    \qquad
    \widetilde W_u
    =
    \check Q_uW_uHZ.
\label{eq:defended-up}
\end{equation}
Each FFN layer has its own trainable low-rank transformation pair
$(\check P_d,\check Q_u)$; we omit the layer index for simplicity here. The low-rank transformation matrices are
incorporated into the transformed weights and not exposed as standalone matrices
during inference. Let $K_{d,u}:=\check P_d\check Q_u$. Applying the same
cross-weight composition as in Stage~I gives
       $\widetilde W_d\widetilde W_u
    =
    Z^{-1}H^{-1}W_dK_{d,u}W_uHZ$. 
Thus, the relation
in Eq. (\ref{eq:B}) exploited in Stage~I of \attack no longer follows.

\subsection{Attack-Aware Row-Matching Objective}
\label{sec:attack-aware-protection}

Stage~II of \attack recovers the vocabulary permutation $\Pi$ and private inputs via one-to-one row matching between $\widehat C$ and $C_0$ using distance $D_{a,i}^{\mathrm{vocab}}$. While our low-rank transformations already break the exact Stage-I relation for $Z$, we further improve them against this Stage-II matching to ensure each row in $\widehat C$ is no closer to its true corresponding row in $C_0$ than to other candidates.

Let $\theta$ denote all trainable low-rank transformations. For each FFN layer $l$, we define
\begin{equation}
    \widehat C_{\theta}^{(l)}
    :=
    \widetilde W_{e,\theta}
    \widetilde W_{g,\theta}^{(l)}
    \bigl(Z^{(l)}\bigr)^{-1},
    \qquad
    C_0^{(l)}
    :=
    W_eW_g^{(l)},
\label{eq:defense-vocab-matrices}
\end{equation}
where $\widetilde W_{e,\theta} = \Pi W_e^\star \check P_e$ and $\widetilde W_{g,\theta}^{(l)} = \check Q_g^{(l)}W_g^{(l)}Z^{(l)}$. 
Using the Stage-II metric of \attack, the distance between row $a$ of $\widehat C_{\theta}^{(l)}$ and row $i$ of $C_0^{(l)}$ is $D_{a,i}^{\mathrm{vocab},(l)}(\theta) := m^{-1} \bigl\| (\widehat C_{\theta}^{(l)})_{a,:} - (C_0^{(l)})_{i,:} \bigr\|_2^2$. Its distance to the correct plaintext token $\pi(a)$ is therefore $D_{a}^{+,(l)}(\theta) := D_{a,\pi(a)}^{\mathrm{vocab},(l)}(\theta)$.

To obscure this correct match, we contrast it against the closest incorrect rows. Given training rows $\mathcal Q\subseteq[n]$ from $\widehat C_{\theta}^{(l)}$ and candidates $\mathcal V\subseteq[n]$ from $C_0^{(l)}$ (with $\pi(a)\in\mathcal V, \forall a\in\mathcal Q$), let $\mathcal H_a^{(l)}$ be the $K$ indices in $\mathcal V\setminus\{\pi(a)\}$ minimizing $D_{a,j}^{\mathrm{vocab},(l)}(\theta)$. Defining their average distance as $D_a^{-,(l)}(\theta) := K^{-1}\sum_{j\in\mathcal H_a^{(l)}} D_{a,j}^{\mathrm{vocab},(l)}(\theta)$, we minimize
    $\mathcal L_C^{(l)}(\theta)
    :=
    \frac{1}{|\mathcal Q|}
    \sum_{a\in\mathcal Q}
    \operatorname{softplus}\!\left(
        \frac{
            D_a^{-,(l)}(\theta)
            -
            D_a^{+,(l)}(\theta)
        }{\tau}
    \right)$,
where temperature $\tau>0$ controls smoothness. Minimizing $\mathcal L_C^{(l)}$ discourages the correct row from being closer than the nearest incorrect rows, making the true correspondence harder to identify via Stage-II matching.
Finally, since $\Pi$ could be recovered from \emph{any} poorly protected layer, a simple average of $\mathcal L_C^{(l)}$ may underemphasize vulnerabilities. Thus, letting $\mathcal T(\theta)$ denote the $K_L$ layers with the largest $\mathcal L_C^{(l)}(\theta)$, we optimize the worst-case loss: $\mathcal L_C(\theta) := \frac{1}{K_L} \sum_{l\in\mathcal T(\theta)} \mathcal L_C^{(l)}(\theta)$.

\subsection{Utility Recovery via Distillation}
\label{sec:utility-distillation}

Because the low-rank pairs introduced above satisfy
$\check P\check Q\neq I_d$, they alter the original model computation and
may degrade model utility. We therefore use the plaintext model as the
teacher and the transformed model as the student, and optimize $\theta$
to align their output distributions.

For a token sequence $S$, let
$p_t(\cdot\mid S_{<t})$ and
$p_s(\cdot\mid S_{<t};\theta)$ denote the teacher's and student's
next-token distributions at position $t$, respectively. We define the
distillation objective as the average of the KL divergences in both
directions
\begin{equation}
    \mathcal L_A(\theta)
    :=
    \frac{1}{2}
    \mathbb E_{S,t}\!\left[
        D_{\mathrm{KL}}\!\left(
            p_t(\cdot\mid S_{<t})
            \,\Vert\,
            p_s(\cdot\mid S_{<t};\theta)
        \right)
        +
        D_{\mathrm{KL}}\!\left(
            p_s(\cdot\mid S_{<t};\theta)
            \,\Vert\,
            p_t(\cdot\mid S_{<t})
        \right)
    \right].
\label{eq:ability-loss}
\end{equation}

Combining the row-matching objective in
Section~\ref{sec:attack-aware-protection} with the distillation objective,
we optimize
\begin{equation}
    \min_{\theta}
    \quad
    \mathcal L(\theta)
    =
    \mathcal L_A(\theta)
    +
    \lambda_C\mathcal L_C(\theta),
\label{eq:total-protection-objective}
\end{equation}
where $\lambda_C$ balances the two objectives.

\section{Evaluation}
\label{sec:evaluation}

\subsection{Experimental Setup}
\label{sec:experimental-setup}

\textbf{Models.}
Following AloePri~\citep{aloepri2026}, we evaluate both dense and mixture-of-experts (MoE) LLMs.
Specifically, we consider four dense LLMs spanning different scales and architectures: Qwen3-0.6B, Qwen3-1.7B~\citep{yang2025qwen3} and Llama3-8B~\citep{grattafiori2024llama3}.
We additionally evaluate the MoE model Qwen3-30B-A3B~\citep{yang2025qwen3}.


\textbf{Datasets and Metrics.}
For privacy evaluation, we adopt the PUPA benchmark~\citep{siyan-etal-2025-papillon}, following AloePri~\citep{aloepri2026}.
PUPA contains prompts involving personally identifiable information (PII).
We evaluate prompt recovery using four metrics.
The Text Token Recovery Success Ratio (TTRSR) measures the percentage of original tokens correctly recovered by the attacker.
The PII Recovery Success Ratio (PIIRSR) measures the percentage of personally identifiable information, such as names, addresses, and phone numbers, successfully reconstructed from the protected representations.
Recovered Text Cosine Similarity (CosSim) measures the semantic similarity between the recovered text and the original plaintext by computing the cosine similarity between their BGE-M3 embeddings \citep{chen-etal-2024-m3}.
BLEU-4 measures the $n$-gram overlap between the recovered text and the original plaintext.

For utility evaluation, we consider WikiText-2~\citep{Merity2017wikitext2} to measure perplexity (PPL), MMLU~\citep{hendrycks2021mmlu} and C-Eval~\citep{huang2023ceval} to evaluate general knowledge and reasoning capabilities, and PIQA~\citep{bisk2020piqa} to evaluate physical commonsense reasoning.
We adopt FineWeb~\citep{penedo2024fineweb} to train the proposed low-rank transformations.


\textbf{Baselines.}
For privacy attacks, we consider the Vocabulary-Matching Attack (VMA)~\citep{thomas2025hidden}, the Invariant Attack (IA)~\citep{lin2024inversion}, the Embedding Inversion Attack (EIA)~\citep{song2020information}, the Inversion Model Attack (IMA) \citep{kugler2021invbert}, and the proposed \attack. For privacy-preserving inference baselines, we compare our method with representative DP-based approaches, including SANTEXT~\citep{santext2021}, RANTEXT~\citep{tong2025inferdpt}, and DP-Forward~\citep{dpforward2023}, as well as the state-of-the-art covariant transformation-based method AloePri~\citep{aloepri2026}. For AloePri, we set the embedding perturbation coefficient $\alpha_e$ to $1.0$ as suggested in \citet{aloepri2026}. Additional details are provided in Appendix~\ref{sec:attacker_detail}.

\begin{table}[t]
\vspace{-0.2in}
\centering
\caption{Recovery performance against STIP, \textsc{ConjFormer}, and AloePri.}
\label{tab:recovery_results}
\small
\setlength{\tabcolsep}{4pt}
\renewcommand{\arraystretch}{1.05}
\begin{tabular}{l|cc|cc|cc}
\toprule
\multirow{2}{*}{Model}
& \multicolumn{2}{c|}{\shortstack{STIP \\ \citep{stip2026}}}
& \multicolumn{2}{c|}{\shortstack{\textsc{ConjFormer} \\ \citep{conjformer2026}}}
& \multicolumn{2}{c}{\shortstack{AloePri \\ \citep{aloepri2026}}} \\
\cmidrule(lr){2-3}
\cmidrule(lr){4-5}
\cmidrule(lr){6-7}
& $Z$ Recovery & $P_{in}$ Recovery
& $Z$ Recovery & $U$ MSE
& $Z$ Recovery & $\Pi$ Recovery \\
\midrule

Qwen3-1.7B
& 100.00\% & 100.00\%
& 100.00\% & $3.32\times10^{-14}$
& 100.00\% & 98.97\% \\

Llama3-8B
& 100.00\% & 100.00\%
& 100.00\% & $5.69\times10^{-14}$
& 100.00\% & 99.83\% \\


Qwen3-30B-A3B
& 100.00\% & 100.00\%
& 100.00\% & $3.24\times10^{-12}$
& 100.00\% & 99.90\% \\

\bottomrule
\end{tabular}
\vspace{-0.2in}
\end{table}

\begin{table*}[t]
\centering
\caption{Attack performance against STIP, \textsc{ConjFormer}, and AloePri. All results are reported in percentage (\%).}
\label{tab:pupa-comparison}
\small
\setlength{\tabcolsep}{2.8pt}
\renewcommand{\arraystretch}{1.05}
\begin{tabular}{lc|ccc|ccc|ccc}
\toprule
\multirow{2}{*}{Model} &
\multirow{2}{*}{Attack} &
\multicolumn{3}{c|}{STIP} &
\multicolumn{3}{c|}{\textsc{ConjFormer}} &
\multicolumn{3}{c}{AloePri} \\
\cmidrule(lr){3-5}
\cmidrule(lr){6-8}
\cmidrule(lr){9-11}
&
& TTRSR & PIIRSR & BLEU-4
& TTRSR & PIIRSR & BLEU-4
& TTRSR & PIIRSR & BLEU-4 \\
\midrule

\multirow{4}{*}{Qwen3-1.7B}
& \textbf{Ours}
& \textbf{100.00} & \textbf{95.58} & \textbf{100.00}
& \textbf{100.00} & \textbf{95.58} & \textbf{100.00}
& \textbf{100.00} & \textbf{95.58} & \textbf{100.00} \\
& VMA
& 100.00 & 95.58 & 100.00
& -- & -- & --
& 0.02 & 0.54 & 0.00 \\
& IA
& 33.69 & 7.42 & 7.85
& 32.83 & 7.46 & 5.94
& 1.57 & 0.97 & 0.03 \\
& EIA
& 0.00 & 0.90 & 0.00
& 0.00 & 1.29 & 0.00
& 0.00 & 1.01 & 0.00 \\
\midrule

\multirow{4}{*}{Llama3-8B}
& \textbf{Ours}
& \textbf{100.00} & \textbf{95.58} & \textbf{100.00}
& \textbf{100.00} & \textbf{95.58} & \textbf{100.00}
& \textbf{100.00} & \textbf{95.58} & \textbf{100.00} \\
& VMA
& 100.00 & 95.58 & 100.00
& -- & -- & --
& 0.08 & 0.17 & 0.01 \\
& IA
& 35.46 & 7.76 & 8.04
& 34.69 & 7.93 & 7.38
& 0.00 & 1.20 & 0.00 \\
& EIA
& 0.00 & 0.99 & 0.00
& 0.00 & 1.07 & 0.00
& 0.00 & 0.73 & 0.00 \\
\midrule


\multirow{4}{*}{\makecell{Qwen3-30B\\-A3B}}
& \textbf{Ours}
& \textbf{100.00} & \textbf{95.58} & \textbf{100.00}
& \textbf{100.00} & \textbf{95.58} & \textbf{100.00}
& \textbf{100.00} & \textbf{95.58} & \textbf{100.00} \\
& VMA
& 100.00 & 95.58 & 100.00
& -- & -- & --
& 0.00 & 0.77 & 0.00 \\
& IA
& 39.92 & 9.12 & 12.55
& 44.33 & 9.86 & 15.79
& 1.05 & 1.11 & 0.20 \\
& EIA
& 0.00 & 0.95 & 0.00
& 0.00 & 1.07 & 0.00
& 0.00 & 0.86 & 0.00 \\
\bottomrule
\end{tabular}
\vspace{-0.2in}
\end{table*}

\subsection{Attack Evaluation across Model Architectures}
\label{sec:cross-model-recovery}

Table~\ref{tab:recovery_results} reports the two-stage recovery performance of \attack on existing covariant transformation mechanisms. For each model, we report the best result across all evaluated Transformer layers. \attack achieves near-perfect recovery across all three existing mechanisms and model architectures, with the FFN permutation $Z$ in Stage~I recovered at nearly $100\%$ accuracy in all cases. After recovering $Z$, Stage~II further reconstructs the corresponding input-side secret transformations with high accuracy and negligible error. These results demonstrate that the structural leakage exploited by \attack generalizes across both different mechanisms and model architectures. Figure~\ref{fig:attack_recovery} in the Appendix further reports layer-wise results on Llama3-8B, where \attack achieves perfect or near-perfect recovery for most Transformer layers, showing that its effectiveness is not restricted to a particular layer.

We further evaluate end-to-end private prompt reconstruction on the PUPA dataset. Table~\ref{tab:pupa-comparison} reports the strongest result of each attack across evaluated layers. While baseline attacks remain effective against STIP or \textsc{ConjFormer} but largely fail against AloePri, \attack remains consistently effective across all three mechanisms and model architectures, achieving $100\%$ TTRSR and BLEU-4 together with $95.58\%$ PIIRSR in all evaluated settings. Here, $95.58\%$ corresponds to the empirical upper bound of PIIRSR measured on the plaintext PUPA samples using the adopted PII detector. This confirms that recovery of the secret transformations directly translates into severe end-to-end privacy leakage.

\subsection{Comparison with Previous Defense Methods}
\label{defense_results}

Table~\ref{tab:results_17b} compares the utility and privacy of the proposed low-rank transformation mechanism with existing privacy-preserving mechanisms, including DP-based and covariant transformation-based methods, on Qwen3-1.7B. Additional results on Llama3-8B and Qwen3-0.6B are reported in Table~\ref{tab:results_llama3_8b}-\ref{tab:results_06b} in Appendix~\ref{app:add_result}. ``Plaintext'' denotes the unprotected model and serves as the utility upper bound. For SANTEXT and RANTEXT, ``Direct Obs.'' reports the fraction of tokens that remain unchanged after randomized replacement and can therefore be directly recovered by the server. 
As shown in the table, SANTEXT, RANTEXT, and DP-Forward require stronger perturbations to provide meaningful privacy protection, at the cost of sharply increased perplexity and near-random accuracy on downstream benchmarks. Nevertheless, these baselines exhibit substantial empirical token recovery alongside considerable utility degradation.

AloePri preserves substantially higher model utility than the DP-based baselines, but provides essentially no protection against the proposed attack: \attack achieves $100\%$ TTRSR with a cosine similarity of $1.000$ on examined model scales. Since AloePri injects Gaussian noise into the embedding matrix as part of its privacy mechanism, we additionally evaluate an \emph{AloePri-Noise+} variant, in which the perturbation coefficient $\alpha_e$ is increased to reduce the attack success rate. However, the resulting privacy improvement comes at a substantial utility cost. For example, on Qwen3-1.7B, AloePri-Noise+ reduces the \attack TTRSR to $36.46\%$, which remains higher than the $22.24\%$ achieved by our method, while its perplexity increases to $72{,}801.80$ and downstream-task performance largely collapses.

In contrast, the proposed low-rank transformation mechanism achieves a more favorable empirical privacy–utility trade-off under all evaluated attacks. Although it introduces slight utility degradation relative to the plaintext model, the degradation is substantially smaller than that of the competing privacy-preserving baselines, while the effectiveness of \attack, VMA, and IA is consistently reduced. 
Similar trends are observed on the Llama3-8B and Qwen3-0.6B in Table \ref{tab:results_llama3_8b}-\ref{tab:results_06b} in Appendix \ref{app:add_result}. 
These results demonstrate that the proposed mechanism mitigates the privacy leakage exploited by \attack while maintaining a better empirical utility--privacy balance than existing privacy-preserving baselines.
Furthermore, Table \ref{tab:results_17b} additionally evaluates random orthogonal initialization (denoted as `Proposed (Orth. Init.)'), where $\check{P}^{(0)}=BR$ and $\check{Q}^{(0)}=R^\top B^\top$, as an alternative to the default identity-aligned initialization ($\check{P}^{(0)}=B$, $\check{Q}^{(0)}=B^\top$), with $B=[I_r;0]$ and $R$ being a random orthogonal matrix. The results show that this alternative initialization maintains comparable model utility and resistance to existing attacks, indicating that the proposed framework is not restricted to identity-aligned initialization. We further evaluate the proposed defense against potential adaptive attacks specifically targeting its low-rank transformations in Appendix \ref{app:adaptive_attack}, where the results demonstrate its empirical robustness under the evaluated attack settings.



\begin{table*}[t]
\vspace{-0.2in}
\centering
\caption{Utility and privacy comparison on the Qwen3-1.7B model. The best and second-best utility results, excluding Plaintext, are highlighted in bold and underlined, respectively.}
\label{tab:results_17b}
\small
\setlength{\tabcolsep}{4pt}
\begin{tabular}{lccccccc}
\toprule
\multirow{2}{*}{\textbf{Method}}
& \multicolumn{4}{c}{\textbf{Generation Performance}}
& \multicolumn{3}{c}{\textbf{Privacy}} \\
\cmidrule(lr){2-5}\cmidrule(lr){6-8}
& PPL $\downarrow$ & MMLU $\uparrow$ & PIQA $\uparrow$ & C-Eval $\uparrow$
& Attack & TTRSR (\%) $\downarrow$ & CosSim $\downarrow$ \\
\midrule

Plaintext
& 8.7018 & 62.36 & 76.44 & 66.27
& -- & -- & -- \\

SANTEXT
& 523.21 & 27.99 & 52.94 & 27.79
& Direct obs. & 61.99 & 0.729 \\

RANTEXT
& 3611.84 & 26.02 & 49.95 & 25.56
& Direct obs. & 57.29 & 0.698 \\

DP-Forward
& 36827.70 & 25.12 & 49.84 & 24.52
& EIA & 63.92 & 0.742 \\

\midrule

\multirow{3}{*}{AloePri}
& \multirow{3}{*}{24.17}
& \multirow{3}{*}{41.18}
& \multirow{3}{*}{70.62}
& \multirow{3}{*}{39.52}
& \attack & 100 & 1.000 \\
&
&
&
&
& VMA & 0.02 & 0.388 \\
&
&
&
&
& IA & 1.57 & 0.403 \\

\midrule

AloePri-Noise+
& 72801.80 & 25.74 & 48.26 & 26.37
& \attack & 36.46 & 0.556 \\

\midrule

\multirow{4}{*}{Proposed}
& \multirow{4}{*}{\underline{10.8534}}
& \multirow{4}{*}{\textbf{54.84}}
& \multirow{4}{*}{\textbf{73.12}}
& \multirow{4}{*}{\underline{56.39}}
& \attack & 22.24 & 0.452 \\
&
&
&
&
& VMA & 0.00 & 0.379 \\
&
&
&
&
& IA & 1.15 & 0.382 \\
&
&
&
&
& IMA & 0.00 & 0.378 \\

\midrule

\multirow{4}{*}{\textcolor{black}{\makecell[{{@{}l@{}}}]{Proposed \\ (Orth. Init.)}}}
& \multirow{4}{*}{\textbf{10.7744}}
& \multirow{4}{*}{\underline{54.75}}
& \multirow{4}{*}{\underline{72.80}}
& \multirow{4}{*}{\textbf{56.46}}
& \attack & 22.61 & 0.471 \\
&
&
&
&
& VMA & 0.01 & 0.375 \\
&
&
&
&
& IA & 1.28 & 0.393 \\
&
&
&
&
& IMA & 0.00 & 0.355 \\

\bottomrule
\end{tabular}
\vspace{-0.2in}
\end{table*}

\subsection{ablation study}
\label{ablation}

\vspace{-0.4in}

\paragraph{Effect of Stage-I and Stage-II Recovery.}
To investigate how the proposed defense affects the two stages of CROSSWEIGHT, we supply the ground-truth FFN permutation \(Z\) directly to Stage II while keeping the defended model unchanged.
As shown in Table~\ref{tab:stage_ablation}, this
substantially improves the recovery rate of the input
permutation $\Pi$, but does not achieve complete recovery.
This indicates that both Stage-I permutation recovery
errors and Stage-II vocabulary-matching errors contribute
to the defense against \attack.

\vspace{-0.1in}
\paragraph{Effect of Rank Reduction and Attack-Aware Loss.}
To isolate the contributions of the two defense components,
we ablate rank reduction ($r<d$) and the attack-aware
loss $L_C$ on Qwen3-0.6B, where $r=d=1024$ removes the
rank bottleneck and $\lambda_C=0$ disables $L_C$.
As shown in Table~\ref{tab:component_ablation}, the
$\Pi$ recovery rate decreases from 98.72\% to 85.80\%
with rank reduction alone and to 37.17\% with $L_C$
alone. Combining both further reduces it to 15.03\%,
demonstrating their complementary contributions to
the defense against \attack.

\vspace{-0.35in}

\paragraph{Effect of Low-Rank Dimension.}
To investigate the privacy--utility trade-off induced by
rank reduction, we evaluate the proposed defense on
Qwen3-0.6B with varying low-rank dimensions $r$.
As shown in Table~\ref{tab:rank_ablation_qwen06b},
decreasing $r$ reduces both TTRSR and PIIRSR under
\attack, while degrading generation performance.
This trend reflects the trade-off introduced by the
low-rank bottleneck that stronger dimensionality reduction
makes input reconstruction more difficult but also
incurs greater utility loss. Nevertheless, all evaluated
rank settings achieve lower recovery rates against
\attack and better model utility than AloePri
(Table~\ref{tab:results_06b}), demonstrating a favorable
empirical privacy--utility trade-off.



\begin{table}[t]
    \centering
    \color{black}

    \begin{minipage}[t]{0.545\linewidth}
        \centering
        \caption{Effect of Stage-I permutation recovery on
        Stage-II vocabulary matching. Results report input
        permutation $\Pi$ recovery rate (\%).}
        \label{tab:stage_ablation}
        \vspace{2pt}

        \small
        \setlength{\tabcolsep}{2pt}
        \renewcommand{\arraystretch}{1.05}

        \resizebox{\linewidth}{!}{
        \begin{tabular}{@{}lccc@{}}
            \toprule
            \textbf{Stage-II Input}
            & \textbf{Qwen3-0.6B}
            & \textbf{Qwen3-1.7B}
            & \textbf{Llama3-8B} \\
            \midrule
            Ground-truth $Z$
            & 64.25 & 46.32 & 31.38 \\
            Recovered $Z$ (Stage I)
            & \textbf{15.03} & \textbf{11.06} & \textbf{0.80} \\
            \bottomrule
        \end{tabular}
        }
    \end{minipage}
    \hfill
    \begin{minipage}[t]{0.435\linewidth}
        \centering
        \caption{Ablation of rank reduction and
        attack-aware loss on Qwen3-0.6B.}
        \label{tab:component_ablation}
        \vspace{2pt}

        \small
        \setlength{\tabcolsep}{2pt}
        \renewcommand{\arraystretch}{1.05}

        \resizebox{\linewidth}{!}{
        \begin{tabular}{@{}lcccc@{}}
            \toprule
            & \multicolumn{2}{c}{$r=1024$}
            & \multicolumn{2}{c}{$r=1008$} \\
            \cmidrule(lr){2-3}
            \cmidrule(lr){4-5}
            \textbf{Metric}
            & \textbf{w/o $L_C$}
            & \textbf{w/ $L_C$}
            & \textbf{w/o $L_C$}
            & \textbf{w/ $L_C$} \\
            \midrule
            $\Pi$ Recovery (\%) $\downarrow$
            & 98.72 & 37.17 & 85.80
            & \textbf{15.03} \\
            PPL $\downarrow$
            & 19.50 & 20.36 & 20.12 & 20.54 \\
            \bottomrule
        \end{tabular}
        }
    \end{minipage}

\end{table}

\begin{table*}[!t]
\vspace{-0.2in}
    \centering
    \caption{Ablation study on the low-rank dimension $r$ for Qwen3-0.6B.}
    \label{tab:rank_ablation_qwen06b}
    \small
    \begin{tabular}{c
                    cccc
                    ccc}
        \toprule
        \multirow{2}{*}{Rank $r$}
        & \multicolumn{4}{c}{\textbf{Generation Performance}}
        & \multicolumn{3}{c}{\textbf{Privacy}} \\
        \cmidrule(lr){2-5}
        \cmidrule(lr){6-8}
        & PPL $\downarrow$
        & MMLU $\uparrow$
        & PIQA $\uparrow$
        & C-Eval $\uparrow$
        & Attack
        & TTRSR (\%) $\downarrow$
        & PIIRSR (\%) $\downarrow$ \\
        \midrule

        896
        & 27.90
        & 32.57
        & 62.30
        & 29.49
        & \multirow{3}{*}{\attack}
        & \textbf{10.07}
        & \textbf{0.99} \\

        960
        & 23.46
        & 35.52
        & 63.66
        & 34.18
        &
        & 19.72
        & 1.42 \\

        1008
        & \textbf{20.54}
        & \textbf{41.85}
        & \textbf{66.05}
        & \textbf{39.38}
        &
        & 24.39
        & 5.06 \\
        \bottomrule
    \end{tabular}
    \vspace{-0.2in}
\end{table*}

\vspace{-0.2in}

\section{Limitations}
The proposed defense represents our first attempt to mitigate the structural vulnerability exposed by \attack. While it substantially reduces the effectiveness of \attack and other evaluated attacks, these empirical results do not establish formal privacy guarantees against all possible adversaries. Developing rigorous theoretical privacy guarantees and systematically investigating more powerful adaptive attacks remain important directions for future work.

\section{Conclusion}

We identify a critical privacy vulnerability in existing
covariant transformation schemes for private LLM inference. By exploiting the
constraints induced by gated FFN and residual connections, \attack recovers
secret transformations in the transformed FFN by composing transformed weights and then reconstructs private
prompts with near-perfect accuracy across multiple schemes and model
architectures. To mitigate this leakage, we propose an irreversible
transformation mechanism with low-rank transformations,
attack-aware training, and utility-preserving distillation. Experiments show
that it substantially reduces reconstruction effectiveness while achieving a
more favorable empirical privacy--utility trade-off than existing baselines.

\subsection*{AI Use Statement}

In this work, we did not use generative AI tools for any tasks requiring mandatory disclosure. In particular, generative AI tools were not used to develop theoretical models or conceptual frameworks, formulate or prove mathematical claims, design or provide feedback on research methodology or experiments, implement methods, or interpret results. The remaining tasks requiring mandatory disclosure are not applicable to this work.

Additionally, we used generative AI tools for tasks with recommended disclosure, specifically to edit the manuscript to improve readability and to assist with editing and debugging author-written experimental code. We have reviewed all AI-assisted work. All AI-assisted text was manually reviewed and revised by the authors to preserve the intended meaning, and all AI-assisted code modifications were manually inspected and tested by the authors to verify correctness. We take responsibility for the final content of this work, including text, claims, and code produced with the aid of generative AI.

\bibliography{references}
\bibliographystyle{iclr2027_conference}

\appendix

\section{Related Work}
\label{related_work}

\subsection{Privacy-Preserving LLM Inference}


\paragraph{Cryptographic and trusted-hardware approaches.}
Cryptographic approaches protect private inputs and intermediate
representations through primitives such as homomorphic encryption (HE),
secure multiparty computation (MPC), and secret sharing.
SIGMA~\citep{sigma2023} combines secret sharing with function secret sharing
for secure GPT inference, while BumbleBee~\citep{bumblebee2025} and
MPCFormer~\citep{mpcformer2022} design specialized secure protocols for
Transformer inference.
PermLLM~\citep{permllm2024} further employs secure random permutations to
reduce the cost of evaluating nonlinear operations, together with secret
sharing and HE.
Similarly, CENTAUR~\citep{centaur2025} combines random permutation with secure
computation to improve the efficiency of private Transformer inference.
Although these methods provide cryptographic protection under their respective security assumptions, they typically incur substantial computational and communication overhead.
Trusted-hardware approaches instead rely on hardware-isolated execution environments. For example, PipeLLM~\citep{pipellm2025} leverages GPU confidential computing together with speculative pipelined encryption for confidential LLM serving. In contrast, our setting requires no trusted hardware and directly deploys an obfuscated checkpoint to an honest-but-curious server.

\paragraph{Perturbation-based approaches.}
Another line of work protects inference inputs by perturbing either discrete
tokens or their continuous representations.
SANTEXT~\citep{santext2021} applies differentially private text sanitization,
while RANTEXT~\citep{tong2025inferdpt} perturbs input tokens through a
local-DP mechanism for black-box LLM inference.
At the representation level, DP-Forward~\citep{dpforward2023} injects
calibrated noise into embeddings or intermediate hidden states during the
forward pass.
Split-and-Denoise~\citep{mai2024split}
perturbs representations transmitted from the client and employs a denoising
module to mitigate the resulting utility degradation. DEL~\citep{gu2026del} further combines embedding projection with 
server-side soft prompts to compensate for the utility degradation caused by
privacy-preserving perturbation. However, these perturbation-based methods generally face an inherent
privacy--utility trade-off, as stronger perturbations for improved privacy
can lead to substantial degradation in model utility.

\paragraph{Covariant Transformation-based Obfuscation.}
Covariant transformation provides an efficient approach to privacy-preserving
LLM inference in terms of both computational overhead and model utility.
The core idea is to jointly transform private inputs, intermediate
representations, and the corresponding model weights using secret
transformations, thereby concealing the plaintext inputs and representations
from the inference server while preserving the underlying plaintext
computation.
STIP~\citep{stip2026} applies secret feature-space permutations and
correspondingly transforms the model parameters to enable efficient private
Transformer inference.
\textsc{ConjFormer}~\citep{conjformer2026} constructs an orthogonally
equivariant Transformer whose computation can be performed directly in a
secretly transformed feature space.
AloePri~\citep{aloepri2026} further combines vocabulary permutation, noise
injection, and compatible linear transformations while remaining compatible
with existing LLM inference engines by permuting token indices rather than
token embeddings.
Compared with perturbation-based methods, they can preserve near-lossless model utility while also demonstrating empirical robustness against existing reconstruction attacks.


\subsection{Privacy Attacks on LLM Inference}


\paragraph{Representation-inversion attacks.}
A substantial body of work studies the reconstruction of private text from
embeddings or intermediate hidden states.
Simple nearest-neighbor attacks recover tokens by matching observed
representations against a known embedding table \citep{tong2025inferdpt}, whereas optimization-based
attacks search directly for inputs whose representations match the observed
ones.
InvBERT~\citep{kugler2021invbert} trains an inversion model to reconstruct
text from contextualized word embeddings.
Vec2Text~\citep{morris2023text} further formulates embedding inversion as an
iterative generation problem, repeatedly refining a candidate reconstruction
using the discrepancy between its re-embedded representation and the target
embedding.
More recently, the internal-state inversion attack of
Dong et al.~\citep{dong2025depth} demonstrates that even representations from
deep LLM layers can retain substantial information about the original input.
These attacks can reconstruct the text corresponding to observed hidden representations. However, they are not applicable to transformation-based obfuscation, where representations are transformed by secret transformations. For example, under a secret permutation, inverting the observed hidden states would recover the corresponding permuted tokens rather than the true plaintext tokens.

\paragraph{Transformation-recovery attacks.}
A complementary line of work exploits structural relationships introduced by
the transformation mechanism itself.
The Invariant Attack (IA)~\citep{lin2024inversion} exploits statistical or
algebraic quantities that remain unchanged under embedding transformation to
recover the correspondence between plaintext and transformed representations.
The Vocabulary-Matching Attack (VMA)~\citep{thomas2025hidden} exploits
relationships between known plaintext model components and their transformed
counterparts to recover hidden vocabulary permutations.
AloePri~\citep{aloepri2026} further considers variants of invariant-based
attacks that exploit gate and attention structures when evaluating the
security of covariant transformation.


\section{Compatibility of AloePri's Key Matrices}
\label{app:aloepri-key-compatibility}

AloePri constructs a family of rectangular expansion and contraction key matrices
from a shared set of base matrices. Let $h$ denote the expansion parameter,
such that
\begin{equation}
    d'=d+2h.
\end{equation}
The construction first generates an invertible matrix
$B\in\mathbb{R}^{d\times d}$, two auxiliary matrices
\begin{equation}
    E\in\mathbb{R}^{d\times h},
    \qquad
    F\in\mathbb{R}^{h\times d},
\end{equation}
and an orthogonal mixing matrix
$R\in\mathbb{R}^{d'\times d'}$ satisfying $RR^{\top}=I_{d'}$.

For each expansion-key index $\rho$, AloePri samples
$C_{\rho}\in\mathbb{R}^{d\times h}$ satisfying
\begin{equation}
    C_{\rho}F=0
\label{eq:aloepri-c-null}
\end{equation}
and constructs
\begin{equation}
    P_{\rho}
    =
    \begin{bmatrix}
        B & C_{\rho} & E
    \end{bmatrix}R
    \in\mathbb{R}^{d\times d'}.
\label{eq:aloepri-expansion-key}
\end{equation}
Equivalently, the rows of $C_{\rho}$ are sampled from
$\operatorname{null}(F^{\top})$.

Similarly, for each contraction-key index $\sigma$, it samples
$D_{\sigma}\in\mathbb{R}^{h\times d}$ satisfying
\begin{equation}
    ED_{\sigma}=0
\label{eq:aloepri-d-null}
\end{equation}
and constructs
\begin{equation}
    Q_{\sigma}
    =
    R^{\top}
    \begin{bmatrix}
        B^{-1}\\
        F\\
        D_{\sigma}
    \end{bmatrix}
    \in\mathbb{R}^{d'\times d}.
\label{eq:aloepri-contraction-key}
\end{equation}
Equivalently, the columns of $D_{\sigma}$ are sampled from
$\operatorname{null}(E)$.

For any $P_{\rho}$ and $Q_{\sigma}$ generated from these shared base
matrices, we have
\begin{equation}
P_{\rho}Q_{\sigma}
=
\begin{bmatrix}
    B & C_{\rho} & E
\end{bmatrix}
RR^{\top}
\begin{bmatrix}
    B^{-1}\\
    F\\
    D_{\sigma}
\end{bmatrix}
=
BB^{-1}+C_{\rho}F+ED_{\sigma}
=
I_d.
\label{eq:aloepri-cross-compatibility-proof}
\end{equation}
Importantly, this identity holds for every expansion key $P_{\rho}$ and
contraction key $Q_{\sigma}$ generated from the same shared base matrices,
rather than only for a uniquely paired $(P_{\rho},Q_{\rho})$.

\section{Additional Proofs}
\label{app:proofs}
\subsection{Necessity of the FFN Intermediate Transformation Form}
\label{app:ffn-constraint}

To characterize the constraints that a transformation family must satisfy
to preserve gated FFN computation, we consider SiLU-based SwiGLU, which is
widely adopted in modern LLMs. Any transformation family intended to support
a broad class of gated FFNs must, in particular, preserve this commonly used
instance. We show that, within the class of invertible linear
transformations, the intermediate-space transformation form in
Eq.~(\ref{eq:obf-down}) is not merely sufficient but necessary for exact
preservation of the SiLU-based gated FFN computation.

Let
\[
\phi(t):=\operatorname{SiLU}(t)
=
t\,\sigma(t)
=
\frac{t}{1+e^{-t}},
\]
where $\sigma(t)=1/(1+e^{-t})$ is the sigmoid function, and let
$\phi(\cdot)$ act element-wise on vectors. To isolate the
intermediate-space constraint, consider arbitrary gate- and up-branch
representations
$a,b\in\mathbb{R}^{1\times m}$. Let
$A_g,A_u,A_d\in\mathbb{R}^{m\times m}$ be invertible linear
transformations applied after the gate projection, after the up projection,
and before the down projection, respectively. Exact preservation of the
gated intermediate computation requires
\begin{equation}
\left(
    \phi(aA_g)\odot bA_u
\right)A_d
=
\phi(a)\odot b,
\qquad
\forall\,a,b\in\mathbb{R}^{1\times m}.
\label{eq:generic-ffn-equiv}
\end{equation}

\begin{theorem}[Necessary Form of Gated-FFN-Preserving Transformations]
\label{thm:ffn-necessary}
Suppose $A_g,A_u,A_d$ are invertible and satisfy
Eq.~(\ref{eq:generic-ffn-equiv}) for all
$a,b\in\mathbb{R}^{1\times m}$. Then there exist a permutation matrix
$Z\in\{0,1\}^{m\times m}$ and an invertible diagonal matrix
$H=\operatorname{Diag}(h_1,\ldots,h_m)$ such that
\begin{equation}
A_g=Z,
\qquad
A_u=HZ,
\qquad
A_d=Z^{-1}H^{-1}.
\label{eq:necessary-form}
\end{equation}
\end{theorem}

\begin{proof}
For row vectors $p$ and $q$, we have
$p\odot q=q\operatorname{Diag}(p)$. Therefore,
Eq.~(\ref{eq:generic-ffn-equiv}) can be rewritten as
\[
bA_u
\operatorname{Diag}\!\left(\phi(aA_g)\right)
A_d
=
b\operatorname{Diag}\!\left(\phi(a)\right).
\]
Since this equality holds for every $b$,
\begin{equation}
A_u
\operatorname{Diag}\!\left(\phi(aA_g)\right)
A_d
=
\operatorname{Diag}\!\left(\phi(a)\right),
\qquad
\forall\,a.
\label{eq:diag-functional}
\end{equation}

\paragraph{Step 1: Characterizing the gate-side transformation.}
For SiLU,
\[
\phi'(0)=\frac{1}{2},
\qquad
\phi''(0)=\frac{1}{2},
\]
so both derivatives are nonzero. Let $r_j$ denote the $j$-th row of
$A_g$. Differentiating Eq.~(\ref{eq:diag-functional}) with respect to
$a_j$ and evaluating at $a=0$ gives
\[
\phi'(0)
A_u\operatorname{Diag}(r_j)A_d
=
\phi'(0)E_{jj},
\]
where $E_{jj}$ contains a single nonzero entry at $(j,j)$. Since
$\phi'(0)\neq0$,
\begin{equation}
A_u\operatorname{Diag}(r_j)A_d
=
E_{jj}.
\label{eq:first-derivative}
\end{equation}

Differentiating twice with respect to $a_j$ gives
\[
\phi''(0)
A_u
\operatorname{Diag}(r_j\odot r_j)
A_d
=
\phi''(0)E_{jj}.
\]
Since $\phi''(0)\neq0$,
\begin{equation}
A_u
\operatorname{Diag}(r_j\odot r_j)
A_d
=
E_{jj}.
\label{eq:second-same}
\end{equation}
Comparing Eqs.~(\ref{eq:first-derivative}) and
(\ref{eq:second-same}) and using the invertibility of $A_u$ and $A_d$
yields
\begin{equation}
r_j\odot r_j=r_j.
\label{eq:binary-row}
\end{equation}
Hence every entry of $A_g$ is either $0$ or $1$.

For two distinct coordinates $j\neq k$, taking the mixed second derivative
of Eq.~(\ref{eq:diag-functional}) with respect to $a_j$ and $a_k$ gives
\[
\phi''(0)
A_u
\operatorname{Diag}(r_j\odot r_k)
A_d
=
0.
\]
Again using $\phi''(0)\neq0$ and the invertibility of $A_u$ and $A_d$,
we obtain
\begin{equation}
r_j\odot r_k=0,
\qquad
j\neq k.
\label{eq:disjoint-support}
\end{equation}
Thus, distinct rows of $A_g$ have disjoint supports. Because $A_g$ is
invertible, every row is nonzero. The $m$ nonzero rows therefore have
pairwise disjoint supports over $m$ coordinates, implying that every row
and every column contains exactly one nonzero entry. Together with
Eq.~(\ref{eq:binary-row}), this gives
\begin{equation}
A_g=Z
\end{equation}
for some permutation matrix $Z$.

\paragraph{Step 2: Characterizing the up- and down-side transformations.}
Substituting $A_g=Z$ into Eq.~(\ref{eq:diag-functional}) and using the
element-wise property
\[
\phi(aZ)=\phi(a)Z
\]
gives
\[
A_u
\operatorname{Diag}\!\left(\phi(a)Z\right)
A_d
=
\operatorname{Diag}\!\left(\phi(a)\right).
\]
For a permutation matrix $Z$,
\[
\operatorname{Diag}(vZ)
=
Z^{-1}\operatorname{Diag}(v)Z.
\]
Hence
\begin{equation}
\left(A_uZ^{-1}\right)
\operatorname{Diag}\!\left(\phi(a)\right)
\left(ZA_d\right)
=
\operatorname{Diag}\!\left(\phi(a)\right).
\label{eq:diagonal-preservation}
\end{equation}

Since $\phi'(0)\neq0$, the inverse function theorem implies that SiLU is
locally invertible around the origin. Therefore,
$\operatorname{Diag}(\phi(a))$ contains an open neighborhood of the zero
matrix within the vector space of diagonal matrices. Because both sides of
Eq.~(\ref{eq:diagonal-preservation}) depend linearly on this diagonal
matrix, the identity extends to every diagonal matrix $D$:
\begin{equation}
BDC=D,
\qquad
\text{for every diagonal }D,
\label{eq:BDC}
\end{equation}
where
\[
B:=A_uZ^{-1},
\qquad
C:=ZA_d.
\]

Taking $D=E_{ii}$ in Eq.~(\ref{eq:BDC}) gives
\[
Be_i e_i^{\mathsf T}C
=
e_i e_i^{\mathsf T}.
\]
The left-hand side is the outer product of the $i$-th column of $B$ and
the $i$-th row of $C$. Since the right-hand side has support only at
$(i,i)$, both vectors can have support only on coordinate $i$. Because
$B$ and $C$ are invertible, there exists a nonzero scalar $h_i$ such that
\[
Be_i=h_i e_i,
\qquad
e_i^{\mathsf T}C=h_i^{-1}e_i^{\mathsf T}.
\]
Thus,
\[
B=H,
\qquad
C=H^{-1},
\]
where
$H=\operatorname{Diag}(h_1,\ldots,h_m)$ is invertible. Recalling the
definitions of $B$ and $C$, we obtain
\[
A_u=HZ,
\qquad
A_d=Z^{-1}H^{-1}.
\]
Together with $A_g=Z$, this proves
Eq.~(\ref{eq:necessary-form}).
\end{proof}

\subsection{Proof of Lemma~\ref{lem:scale-cancel}}
\label{app:proof-scale-cancel}

\begin{proof}
Let
\[
H=\operatorname{Diag}(h_1,\ldots,h_m).
\]
Then
\begin{equation}
    [H^{-1}MH]_{ij}
    =
    \frac{h_j}{h_i}M_{ij}.
\end{equation}
Hence,
\begin{equation}
[\mathcal{I}(H^{-1}MH)]_{ij}
    =
    \frac{h_j}{h_i}M_{ij}
    \frac{h_i}{h_j}M_{ji} 
    =
    M_{ij}M_{ji}
    =
    [\mathcal{I}(M)]_{ij}.
\end{equation}
Therefore,
\begin{equation}
    \mathcal{I}(H^{-1}MH)=\mathcal{I}(M).
\end{equation}

Moreover, simultaneous row and column permutations are equivariant under
$\mathcal{I}$, i.e.,
\begin{equation}
    \mathcal{I}(Z^{-1}AZ)
    =
    Z^{-1}\mathcal{I}(A)Z.
\end{equation}
Applying the above two identities to
$B=Z^{-1}H^{-1}MHZ$
yields
\begin{equation}
    \mathcal{I}(B)
    =
    Z^{-1}\mathcal{I}(M)Z,
\end{equation}
which proves Lemma~\ref{lem:scale-cancel}.
\end{proof}

\subsection{Input--FFN Compatibility in STIP and \textsc{ConjFormer}}
\label{app:input_obfuscation}

We detail how the input transformation and FFN weight transformation in
STIP and \textsc{ConjFormer} induce the compatibility relations used in
Section~\ref{sec:stage2}.

\paragraph{STIP.}
STIP applies a feature-space permutation $\pi$ to the token embeddings
before they are sent to the server. Specifically, given the plaintext
token embeddings $X_e$, the server observes
\begin{equation}\label{stip_input}
    \widetilde X_e = X_e \pi.
\end{equation}
For the gated FFN, STIP transforms the gate, up, and down projections as
\begin{equation}\label{stip_ffn}
    \widetilde W_g=\pi^{\mathsf T}W_gZ,\qquad
    \widetilde W_u=\pi^{\mathsf T}W_u Z,\qquad
    \widetilde W_d=Z^{-1}W_d\pi,
\end{equation}
where $Z$ corresponds to the FFN-intermediate permutation used by STIP.
Therefore, under our notation,
\[
    P_{\mathrm{in}}=\pi,
    \qquad
    Q_g=\pi^{\mathsf T}.
\]
Since $\pi$ is a permutation matrix,
$\pi^{\mathsf T}=\pi^{-1}$, and hence
\begin{equation}
    P_{\mathrm{in}}Q_g
    =
    \pi\pi^{\mathsf T}
    =
    I_d.
\end{equation}
Thus, the input permutation in STIP is exactly the inverse of the
input-side key $Q_g$ applied to the gate projection.

\paragraph{\textsc{ConjFormer}.}
\textsc{ConjFormer} applies a secret orthogonal transformation to the
token embeddings and conjugates the Transformer weights accordingly.
To distinguish the notation in its original formulation from ours,
let $R\in\mathbb{R}^{d\times d}$ denote the secret orthogonal matrix.
The transmitted embeddings are
\begin{equation}
    \widetilde X_e=X_eR^{\mathsf T}.
\end{equation}

For a gated FFN, \textsc{ConjFormer} uses the PyTorch convention
$XW^{\mathsf T}$ and transforms the gate, up, and down projections as
\begin{equation}
    \widehat W_{\mathrm{gate}}
    = Z^{\mathsf T}W_{\mathrm{gate}}R^{\mathsf T},\quad
    \widehat W_{\mathrm{up}}
    = Z^{\mathsf T}W_{\mathrm{up}}R^{\mathsf T},\quad
    \widehat W_{\mathrm{down}}
    = R W_{\mathrm{down}}Z,
\label{eq:conjformer-original-ffn}
\end{equation}
where $Z$ is the permutation applied in the FFN intermediate space.

Our formulation instead writes linear projections as $XW$. Accordingly,
we define
\[
W_g=W_{\mathrm{gate}}^{\mathsf T},\qquad
W_u=W_{\mathrm{up}}^{\mathsf T},\qquad
W_d=W_{\mathrm{down}}^{\mathsf T},
\]
and similarly
\[
\widetilde W_g=\widehat W_{\mathrm{gate}}^{\mathsf T},\qquad
\widetilde W_u=\widehat W_{\mathrm{up}}^{\mathsf T},\qquad
\widetilde W_d=\widehat W_{\mathrm{down}}^{\mathsf T}.
\]
Transposing Eq.~(\ref{eq:conjformer-original-ffn}) gives
\begin{equation}
    \widetilde W_g = R W_g Z,\quad
    \widetilde W_u = R W_u Z,\quad
    \widetilde W_d = Z^{-1}W_dR^{\mathsf T},
\label{eq:conjformer-our-notation}
\end{equation}
where $Z^{\mathsf T}=Z^{-1}$ since $Z$ is a permutation matrix.

Meanwhile, the input transformation in our notation is
\[
U:=R^{\mathsf T}.
\]
Since $R$ is orthogonal,
\[
R=(R^{\mathsf T})^{-1}=U^{-1}.
\]
Therefore, Eq.~(\ref{eq:conjformer-our-notation}) becomes
\begin{equation}\label{conjformer_ffn}
    \widetilde W_g = U^{-1}W_gZ,\quad
    \widetilde W_u = U^{-1}W_uZ,\quad
    \widetilde W_d = Z^{-1}W_dU.
\end{equation}
Comparing these expressions with Eq.~(\ref{eq:obf-down}), we identify
\[
Q_g=Q_u=U^{-1},\qquad
P_d=U,\qquad
H=I_m.
\]
Consequently,
\[
UQ_g=UQ_u=I_d.
\]

Hence, in both STIP and \textsc{ConjFormer}, the transformation applied
to the transmitted token embeddings is the inverse of the input-side
key $Q_g$ appearing in the FFN projection.


\section{Detailed Framework Architecture}
\label{app:framework-details}

\begin{figure*}[t]
    \centering
    \includegraphics[width=\textwidth]{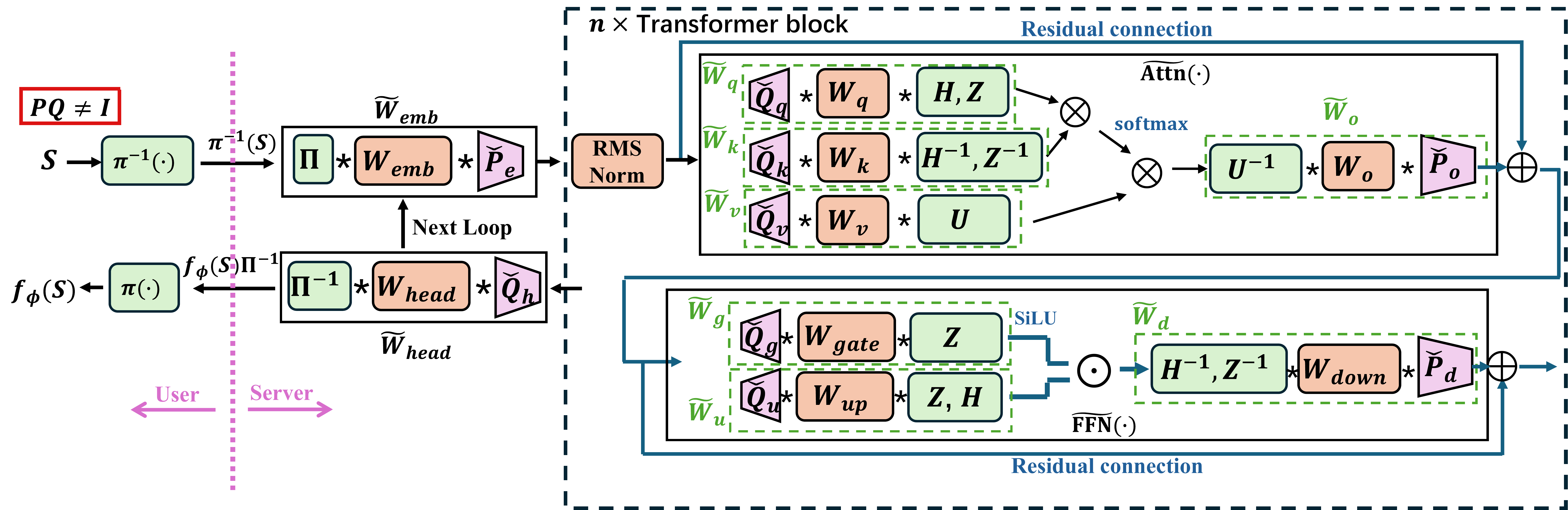}
    \caption{
    Detailed architecture of the proposed irreversible transformation framework.
    The framework follows the token-index-based inference interface structure of AloePri~\citep{aloepri2026},
    while replacing the original compatible transformation matrices with
    trainable low-rank transformations.
    The low-rank transformations are folded into the deployed transformed model weights,
    while the client only applies the secret vocabulary permutation during
    online inference.
    }
    \label{fig:full-framework}
\end{figure*}

As illustrated in Figure~\ref{fig:full-framework}, the proposed mechanism largely
follows the token-index-based deployment and module-wise transformation
structure of AloePri~\citep{aloepri2026}. The main difference is that the
original compatible transformation pairs satisfying $PQ=I_d$ are replaced by
trainable low-rank transformations
$\check P\in\mathbb{R}^{d\times r}$ and
$\check Q\in\mathbb{R}^{r\times d}$ with $r<d$.
These transformations are folded into the corresponding model weights and
jointly optimized by the attack-aware and distillation objectives described in
Section~\ref{sec:privacy-framework}.
Below, we provide additional details on how the transformations are integrated
with the model components.

\paragraph{Embedding and model head.}
We retain AloePri's vocabulary-level interface so that the client only performs
a lightweight secret permutation during online inference. Let $\Pi$ denote the
permutation matrix associated with the secret vocabulary permutation $\pi$.
Unlike AloePri, we do not inject additional noise into the embedding or model
head. AloePri introduces such perturbations primarily to reduce the effectiveness
of vocabulary-matching attacks such as VMA, whereas our trainable low-rank
transformations directly break the compatibility condition $PQ=I$ and thereby
provide effective resistance to this class of attacks. Details of the VMA
attack are provided in Appendix~\ref{sec:attacker_detail}. The transformed weights of the embedding and head layers are constructed as
\begin{equation}
    \widetilde W_e
    =
    \Pi W_e \check P_e,
    \qquad
    \widetilde W_h
    =
    \check Q_h W_h \Pi^{-1},
\end{equation}
where $\check P_e$ and $\check Q_h$ are the corresponding trainable low-rank
transformations. During online inference, the client maps plaintext token
indices through the secret permutation $\pi^{-1}(\cdot)$ before transmission and applies the
inverse mapping $\pi(\cdot)$ to the returned token indices. Hence, no embedding computation
is required on the client side.


\paragraph{Attention transformation.}
As illustrated in Figure~\ref{fig:full-framework}, similar to the
attention-specific design of AloePri~\citep{aloepri2026}, we apply paired
diagonal scaling and permutation transformations to the query and key
branches, and an invertible transformation and its inverse to the value and
output branches, respectively. Specifically, the transformed attention weights
are constructed as
\begin{equation}
\begin{aligned}
    \widetilde W_q
    =
    \check Q_q W_q HZ,
    \quad
    \widetilde W_k
    =
    \check Q_k W_k H^{-1}Z,\quad
    \widetilde W_v
    =
    \check Q_v W_v U,
    \quad
    \widetilde W_o
    =
    U^{-1}W_o\check P_o,
\end{aligned}
\label{eq:full-attn-transform}
\end{equation}
where $H$ is an invertible diagonal scaling matrix, $Z$ is a permutation
matrix, $U$ is an invertible transformation in the value space, and
$\check Q_q,\check Q_k,\check Q_v,\check P_o$ are the corresponding trainable
low-rank transformations.

To clarify the role of the attention-specific transformations, we temporarily
omit the low-rank input- and output-side transformations and define
\begin{equation}
    W_q' = W_qHZ,\qquad
    W_k' = W_kH^{-1}Z,\qquad
    W_v' = W_vU,\qquad
    W_o' = U^{-1}W_o.
\end{equation}
For an input representation $X$, the transformed query--key product satisfies
\begin{equation}
\begin{aligned}
    (XW_q')(XW_k')^{\mathsf T}
    =
    XW_qHZ
    \left(XW_kH^{-1}Z\right)^{\mathsf T}
    =
    XW_qHZZ^{\mathsf T}H^{-1}W_k^{\mathsf T}X^{\mathsf T}
    =
    XW_qW_k^{\mathsf T}X^{\mathsf T},
\end{aligned}
\end{equation}
where we use $ZZ^{\mathsf T}=I$ and the fact that $H$ is diagonal.
Similarly, the value--output transformations cancel as
\begin{equation}
    (XW_v')W_o'
    =
    XW_vUU^{-1}W_o
    =
    XW_vW_o.
\end{equation}
Hence, ignoring the low-rank boundary transformations, these paired
transformations protect the intermediate query, key, and value
representations while exactly preserving the plaintext attention computation.


\paragraph{FFN and residual connections.}
The FFN follows the irreversible low-rank construction introduced in
Section~\ref{sec:low-rank-obfuscation}. Specifically,
\begin{equation}
    \widetilde W_g
    =
    \check Q_g W_g Z,
    \qquad
    \widetilde W_u
    =
    \check Q_u W_u HZ,
    \qquad
    \widetilde W_d
    =
    Z^{-1}H^{-1}W_d\check P_d,
\end{equation}
where $Z$ and $H$ denote the FFN permutation and diagonal scaling
transformations, respectively. The outgoing transformations of the attention
and FFN modules are aligned with their residual branches so that both operands
of each residual addition remain in the same transformed representation
space. Consequently, transformed representations can propagate through
successive Transformer blocks without exposing their plaintext counterparts.


\section{Experimental Details}
\label{sec:attacker_detail}

Following AloePri~\citep{aloepri2026}, we implement the attack baselines as follows.

\begin{itemize}
\item \textbf{Vocabulary-Matching Attack (VMA).}
VMA~\citep{thomas2025hidden} considers a known plaintext matrix $X$
and its transformed counterpart
\begin{equation}
    Y=Z_1XZ_2,
    \label{vma_eq}
\end{equation}
where $Z_1$ and $Z_2$ are unknown permutation matrices.
Since a column permutation only reorders the entries within each row,
row-wise sorting eliminates $Z_2$:
\begin{equation}
    \operatorname{RowSort}(Y)
    =
    Z_1\operatorname{RowSort}(X).
\end{equation}
VMA then recovers $Z_1$ by nearest-neighbor matching between the sorted
row signatures of $X$ and $Y$.

For STIP, using the FFN transformations in
Eq.~(\ref{stip_ffn}), the up and down projections can be composed as
\begin{equation}
    \widetilde W_u\widetilde W_d
    =
    \pi^{\mathsf T}W_uW_d\pi.
\end{equation}
This has exactly the form of Eq.~(\ref{vma_eq}), with
$X=W_uW_d$, $Y=\widetilde W_u\widetilde W_d$, and
$Z_1=\pi^{\mathsf T}$.
Since both the plaintext and transformed weights are available under our
threat model, VMA can recover $\pi$, which is also the permutation applied
to the input embeddings in Eq.~(\ref{stip_input}), and thereby invert the
input transformation.

For \textsc{ConjFormer}, however, the feature-space transformations are
dense orthogonal matrices rather than permutations. Consequently,
row-wise sorting does not eliminate the unknown right-side transformation
in general, i.e.,
$\operatorname{RowSort}(XR)\neq\operatorname{RowSort}(X)$ for a general
orthogonal matrix $R$. Hence, the permutation invariant exploited by VMA
does not directly apply to \textsc{ConjFormer}.

For AloePri, composing the transformed embedding and gate-projection weights yields
\begin{equation}
    \widetilde W_e\widetilde W_g
    =
    \Pi (C_0+\Delta) Z,
\end{equation}
where $C_0=W_eW_g$ and $\Delta=\alpha_e\mathcal{E}W_g$ captures the perturbation introduced by AloePri. Using VMA in Eq.~(\ref{vma_eq}), the vocabulary permutation $\Pi$ can then be recovered, enabling reconstruction of the private input, although the recovery accuracy is degraded by the perturbation noise.

The key difference between VMA and \attack is how the unknown right-side
permutation $Z$ is handled. Since VMA does not recover $Z$, it removes
$Z$ by row-wise sorting and therefore matches
\[
    \operatorname{RowSort}(C_0+\Delta)
    \quad\text{against}\quad
    \operatorname{RowSort}(C_0).
\]
In contrast, Stage~I of \attack explicitly recovers $Z$, allowing us to
compute
\[
    \widetilde W_e\widetilde W_g\widehat Z^{-1}
    =
    \Pi(C_0+\Delta)
\]
and directly match the aligned rows of $C_0+\Delta$ against those of
$C_0$.

This distinction is important because row-wise sorting removes not only
the nuisance permutation $Z$, but also the coordinate correspondence
within each row. For any two row vectors $c_i$ and $c_j$,
\begin{equation}
    \left\|
        \operatorname{sort}(c_i)
        -
        \operatorname{sort}(c_j)
    \right\|_2
    =
    \min_{P\in\mathcal{P}_m}
    \|c_i-c_jP\|_2
    \le
    \|c_i-c_j\|_2.
\end{equation}
Hence, sorting can only preserve or reduce the separation between
different vocabulary-row signatures. AloePri's perturbation $\Delta$
therefore more easily changes the nearest-neighbor relation in this
sorted space. By recovering $Z$ first, \attack retains the original
coordinate-wise structure and performs matching in the more
discriminative aligned space, making vocabulary recovery more robust to
the same perturbation.

\item \textbf{Invariant Attack (IA).}
We consider the Gate-IA variant of IA, which exploits a statistical
invariant induced by the compatibility between the input transformation and
the FFN gate projection. Let $e_v\in\mathbb{R}^{1\times d}$ denote the
plaintext embedding of token $v$. For STIP and \textsc{ConjFormer}, the
corresponding transformed embedding can be written as
$\widetilde e_v=e_vP_{\mathrm{in}}$. For AloePri, the corresponding row of
the transformed embedding table is
$\widetilde e_{\pi^{-1}(v)}
=(e_v+\alpha_e\epsilon_v)P_e$,
where $\epsilon_v$ is the $v$-th row of the embedding perturbation
$\mathcal{E}$. In all three cases, the input-side and gate-projection
transformations form a compatible pair, i.e.,
\[
P_{\mathrm{in}}Q_g=I_d
\]
for STIP and \textsc{ConjFormer}, and
$P_eQ_g=I_d$ for AloePri. Together with
$\widetilde W_g=Q_gW_gZ$, this gives
\begin{equation}
    \widetilde e_v\widetilde W_g
    =
    e_vW_gZ
\label{eq:gate-ia-exact-relation}
\end{equation}
for STIP and \textsc{ConjFormer}, whereas for AloePri,
\begin{equation}
    \widetilde e_{\pi^{-1}(v)}\widetilde W_g
    =
    (e_v+\alpha_e\epsilon_v)W_gZ.
\label{eq:gate-ia-aloepri-relation}
\end{equation}

Gate-IA then uses the coordinate mean as a permutation-invariant
token signature. For a row vector $x\in\mathbb{R}^{1\times m}$, define
\begin{equation}
    s(x)
    :=
    \operatorname{Avg}(x)
    =
    \frac{1}{m}\sum_{j=1}^{m}x_j.
\end{equation}
Since $Z$ only permutes the coordinates of a vector, it preserves their
mean. Therefore, for STIP and \textsc{ConjFormer},
Eq.~(\ref{eq:gate-ia-exact-relation}) yields the exact invariant
\begin{equation}
    s\!\left(\widetilde e_v\widetilde W_g\right)
    =
    s\!\left(e_vW_gZ\right)
    =
    s\!\left(e_vW_g\right).
\label{eq:gate-ia-invariant}
\end{equation}
Thus, although the gate-projected vector is permuted in the transformed
model, its coordinate mean is exactly preserved.
For AloePri, the embedding perturbation prevents this exact equality.
Taking the mean on both sides of
Eq.~(\ref{eq:gate-ia-aloepri-relation}) gives
\begin{equation}
    s\!\left(\widetilde e_{\pi^{-1}(v)}\widetilde W_g\right)
    =
    s\!\left(e_vW_g\right)
    +
    \alpha_e s\!\left(\epsilon_vW_g\right).
\label{eq:gate-ia-aloepri}
\end{equation}
The second term perturbs the signature exploited by Gate-IA, thereby
reducing the reliability of signature matching.

Because the plaintext reference model is available under our threat model,
the attacker can pre-compute the plaintext signature
\begin{equation}
    s_v^{(l)}
    :=
    \operatorname{Avg}
    \left(e_vW_g^{(l)}\right)
\end{equation}
for every vocabulary token $v$ and decoder layer $l$. For an observed
transformed token embedding $\widetilde e$, the attacker computes
\begin{equation}
    \widetilde s^{(l)}
    :=
    \operatorname{Avg}
    \left(
        \widetilde e\widetilde W_g^{(l)}
    \right).
\end{equation}
The signatures from multiple decoder layers are concatenated as
\begin{equation}
    \mathbf{s}_v
    =
    \left[
        s_v^{(1)},\ldots,s_v^{(L)}
    \right],
    \qquad
    \widetilde{\mathbf{s}}
    =
    \left[
        \widetilde s^{(1)},\ldots,\widetilde s^{(L)}
    \right],
\end{equation}
and the private token is recovered through nearest-neighbor matching,
with the same procedure applied to the noisy signatures in AloePri:
\begin{equation}
    \widehat v
    =
    \arg\min_{v\in\mathcal V}
    \left\|
        \widetilde{\mathbf{s}}
        -
        \mathbf{s}_v
    \right\|_2.
\label{eq:gate-ia-nn}
\end{equation}



\item \textbf{Embedding Inversion Attack (EIA).}
EIA directly attempts to recover private tokens from their observed
embeddings by nearest-neighbor matching against the plaintext embedding
table. Let $\widetilde e\in\mathbb{R}^{d}$ denote an embedding observed
by the server and let
$E=\{e_v\}_{v\in\mathcal V}$ denote the plaintext token embedding table.
The attacker predicts the private token as
\begin{equation}
    \widehat v
    =
    \arg\min_{v\in\mathcal V}
    d\!\left(\widetilde e,e_v\right),
\end{equation}
where $d(\cdot,\cdot)$ is typically the cosine or Euclidean distance.
EIA therefore assumes that the observed embeddings and the plaintext token embeddings lie in the same representation space and have the same dimensionality. This assumption does not hold under the proposed low-rank transformation, where the transformed embedding matrix \(\widetilde W_e=\Pi W_e\check P_e\) produces \(r\)-dimensional embeddings, whereas the plaintext embedding table is \(d\)-dimensional, with \(r<d\). Consequently, direct nearest-neighbor matching between the transformed and plaintext embeddings is infeasible.

\item \textbf{Inversion Model Attack (IMA).}
IMA considers a stronger training-based attacker that learns an explicit
mapping from the transformed embedding space back to the plaintext space.
Assuming knowledge of the target transformation mechanism, the attacker
iterates over a public training corpus, generates the corresponding
transformed embeddings, and uses the resulting plaintext--transformed pairs
to train an inversion model.

Formally, for the proposed low-rank transformation with
$\widetilde e\in\mathbb{R}^{r}$ and $e\in\mathbb{R}^{d}$, the attacker
learns
\begin{equation}
    f_{\mathrm{inv}}:
    \mathbb{R}^{r}
    \rightarrow
    \mathbb{R}^{d},
\end{equation}
such that
$f_{\mathrm{inv}}(\widetilde e)$ approximates the corresponding plaintext
token embedding. The reconstructed embedding can then be matched against
the plaintext embedding table to recover the token.
Following AloePri, we instantiate the inversion model using a Qwen2 model
with two decoder layers and eight attention heads, trained to map
transformed embeddings back to plaintext token embeddings.

\end{itemize}

\paragraph{Hyperparameters.} For the proposed \attack attack, we separately evaluate MSE and cosine distance as the row-matching metric in Stage I and Stage II and report the best attack performance. For the proposed low-rank transformation mechanism, we set the number of hard-negative candidates to $K=32$. The weight $\lambda_C$ is dynamically adjusted such that
$\lambda_C \lVert \nabla L_C \rVert / \lVert \nabla L_A \rVert = 0.2$.
For each low-rank transformation pair, we initialize the dimensionality-reduction matrix $P\in\mathbb{R}^{d\times r}$ and the dimensionality-expansion matrix $Q\in\mathbb{R}^{r\times d}$ as
$P=B$ and $Q=B^\top$, where
$B=[I_r;0]\in\mathbb{R}^{d\times r}$. 
For Qwen3-0.6B, the hidden-state dimension is $d=1024$, and we set $r=1008$; for Qwen3-1.7B, $d=2048$, and we set $r=2016$; for Llama3-8B, $d=4096$, and we set $r=4032$.
We optimize the trainable parameters using AdamW with a learning rate of $1\times10^{-5}$ and a batch size of 1.
We use the \texttt{sample-10BT} configuration of FineWeb, from which we select the first 16,000 document records for training. The low-rank transformations are trained for one epoch.
All experiments are conducted on a single NVIDIA RTX PRO 6000 GPU. Under this computational budget, we train the proposed low-rank transformations for Qwen3-0.6B, Qwen3-1.7B, and Llama3-8B; experiments on larger models are left for future work.

\textbf{Alternative Initialization.} The identity-based initialization adopted in our experiments is an implementation choice rather than a requirement of the proposed framework. More generally, the low-rank transformation pairs can be initialized using a random orthogonal rotation, i.e., $\check{P}^{(0)}=BR$ and $\check{Q}^{(0)}=R^\top B^\top$, where $B=[I_r;0]$ and $R\in\mathbb{R}^{r\times r}$ satisfies $RR^\top=I_r$. Since $\check{P}^{(0)}\check{Q}^{(0)}=BB^\top$, this alternative preserves the same initial forward computation while changing the coordinate alignment of the individual transformation matrices. As empirically demonstrated in Section \ref{defense_results}, random orthogonal initialization achieves comparable model utility and robustness against CROSSWEIGHT, indicating that the proposed framework is not tied to a particular initialization strategy.

\begin{figure}[t]
    \centering

    \begin{minipage}{\linewidth}
        \centering
        \includegraphics[width=\linewidth]{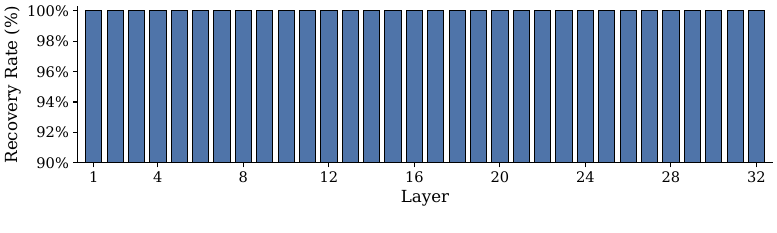}
        
        \vspace{-0.2in}
        \small (a) FFN permutation $Z$ recovery
    \end{minipage}
    \hspace{0.01\linewidth}
    \begin{minipage}{\linewidth}
        \centering
        \includegraphics[width=\linewidth]{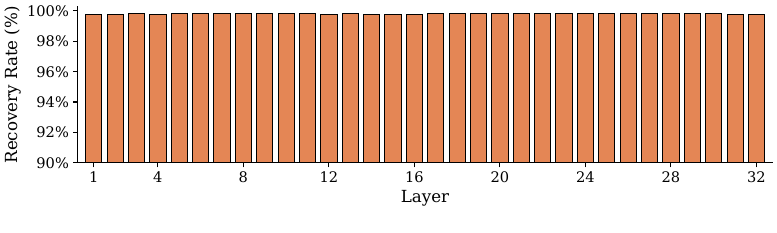}
        
        \vspace{-0.2in}
        \small (b) Input permutation $\Pi$ recovery
    \end{minipage}

    \caption{Layer-wise recovery performance of \attack on Llama3-8B.
    \attack achieves exact or near-exact recovery of both the FFN permutation
    $Z$ and input permutation $\Pi$ across the evaluated Transformer layers.}
    \label{fig:attack_recovery}
\end{figure}

\begin{table*}[t]
\centering
\caption{Utility and privacy comparison on the Llama3-8B model. }
\label{tab:results_llama3_8b}
\small
\setlength{\tabcolsep}{4pt}
\begin{tabular}{lccccccc}
\toprule
\multirow{2}{*}{\textbf{Method}}
& \multicolumn{4}{c}{\textbf{Generation Performance}}
& \multicolumn{3}{c}{\textbf{Privacy}} \\
\cmidrule(lr){2-5}\cmidrule(lr){6-8}
& PPL $\downarrow$ & MMLU $\uparrow$ & PIQA $\uparrow$ & C-Eval $\uparrow$
& Attack & TTRSR (\%) $\downarrow$ & CosSim $\downarrow$ \\
\midrule

Plaintext
& 5.5677 & 65.11 & 80.47 & 52.53
& -- & -- & -- \\

SANTEXT
& 419.6214 & 25.25 & 56.47 & 25.48
& Direct obs. & 56.43 & 0.724 \\

RANTEXT
& 969.1223 & 24.70 & 55.77 & 24.29
& Direct obs. & 50.23 & 0.662 \\

DP-Forward
& 14165.3447 & 24.81 & 48.91 & 24.81
& EIA & 61.97 & 0.741 \\

\midrule

\multirow{3}{*}{AloePri}
& \multirow{3}{*}{13.5576}
& \multirow{3}{*}{27.96}
& \multirow{3}{*}{72.58}
& \multirow{3}{*}{25.04}
& \attack & 100 & 1.000 \\
&
&
&
&
& VMA & 1.60 & 0.413 \\
&
&
&
&
& IA & 0.00 & 0.394 \\

\midrule

AloePri-Noise+
& 11679.0598 & 23.97 & 47.71 & 25.56
& \attack & 68.70 & 0.779 \\

\midrule

\multirow{4}{*}{Proposed}
& \multirow{4}{*}{\underline{8.84}}
& \multirow{4}{*}{\textbf{50.92}}
& \multirow{4}{*}{\underline{77.80}}
& \multirow{4}{*}{\underline{38.26}}
& \attack & 3.51 & 0.406 \\
&
&
&
&
& VMA & 3.49 & 0.394 \\
&
&
&
&
& IA & 0.00 & 0.403 \\
&
&
&
&
& IMA & 0.00 & 0.395 \\

\midrule

\multirow{4}{*}{\textcolor{black}{\makecell[{{@{}l@{}}}]{Proposed \\ (Orth. Init.)}}}
& \multirow{4}{*}{\textbf{8.36}}
& \multirow{4}{*}{\underline{50.51}}
& \multirow{4}{*}{\textbf{78.24}}
& \multirow{4}{*}{\textbf{38.34}}
& \attack & 4.75 & 0.414 \\
&
&
&
&
& VMA & 3.49 & 0.392 \\
&
&
&
&
& IA & 0.00 & 0.355 \\
&
&
&
&
& IMA & 0.00 & 0.339 \\

\bottomrule
\end{tabular}
\vspace{-0.2in}
\end{table*}

\begin{table*}[h]
\centering
\caption{Utility and privacy comparison on the Qwen3-0.6B model.}
\label{tab:results_06b}
\small
\setlength{\tabcolsep}{4pt}
\begin{tabular}{lccccccc}
\toprule
\multirow{2}{*}{\textbf{Method}}
& \multicolumn{4}{c}{\textbf{Generation Performance}}
& \multicolumn{3}{c}{\textbf{Privacy}} \\
\cmidrule(lr){2-5}\cmidrule(lr){6-8}
& PPL $\downarrow$ & MMLU $\uparrow$ & PIQA $\uparrow$ & C-Eval $\uparrow$
& Attack & TTRSR (\%) $\downarrow$ & CosSim $\downarrow$ \\
\midrule

Plaintext
& 18.89 & 47.51 & 67.57 & 45.39
& -- & -- & -- \\

SANTEXT
& 717.81 & 26.73 & 52.99 & 25.26
& Direct obs. & 62.38 & 0.673 \\

RANTEXT
& 688.66 & 27.54 & 52.83 & 28.01
& Direct obs. & 59.32 & 0.692 \\

DP-Forward
& 476671.63 & 23.82 & 50.22 & 23.55
& NN & 63.08 & 0.717 \\

\midrule

\multirow{3}{*}{AloePri}
& \multirow{3}{*}{69.55}
& \multirow{3}{*}{29.58}
& \multirow{3}{*}{59.15}
& \multirow{3}{*}{28.38}
& \attack & 100 & 1.000 \\
&
&
&
&
& VMA & 3.21 & 0.385 \\
&
&
&
&
& IA & 2.30 & 0.404 \\

\midrule

AloePri-Noise+
& 239604.21 & 23.43 & 50.87 & 23.77
& \attack & 36.62 & 0.635 \\

\midrule

\multirow{4}{*}{Proposed}
& \multirow{4}{*}{\textbf{20.54}}
& \multirow{4}{*}{\textbf{41.85}}
& \multirow{4}{*}{\underline{66.05}}
& \multirow{4}{*}{\textbf{39.38}}
& \attack & 24.39 & 0.505 \\
&
&
&
&
& VMA & 0.29 & 0.383 \\
&
&
&
&
& IA & 0.45 & 0.395 \\
&
&
&
&
& IMA & 0.00 & 0.379 \\

\midrule

\multirow{4}{*}{\textcolor{black}{\makecell[{{@{}l@{}}}]{Proposed \\ (Orth. Init.)}}}
& \multirow{4}{*}{\underline{20.81}}
& \multirow{4}{*}{\underline{41.63}}
& \multirow{4}{*}{\textbf{66.65}}
& \multirow{4}{*}{\underline{38.86}}
& \attack & 24.94 & 0.517 \\
&
&
&
&
& VMA & 0.26 & 0.374 \\
&
&
&
&
& IA & 0.41 & 0.392 \\
&
&
&
&
& IMA & 0.00 & 0.364 \\

\bottomrule
\end{tabular}
\vspace{-0.2in}
\end{table*}

\section{Additional Experimental Results}
\label{app:add_result}
\begin{figure}[h]
    \centering
    \includegraphics[width=0.9\linewidth]{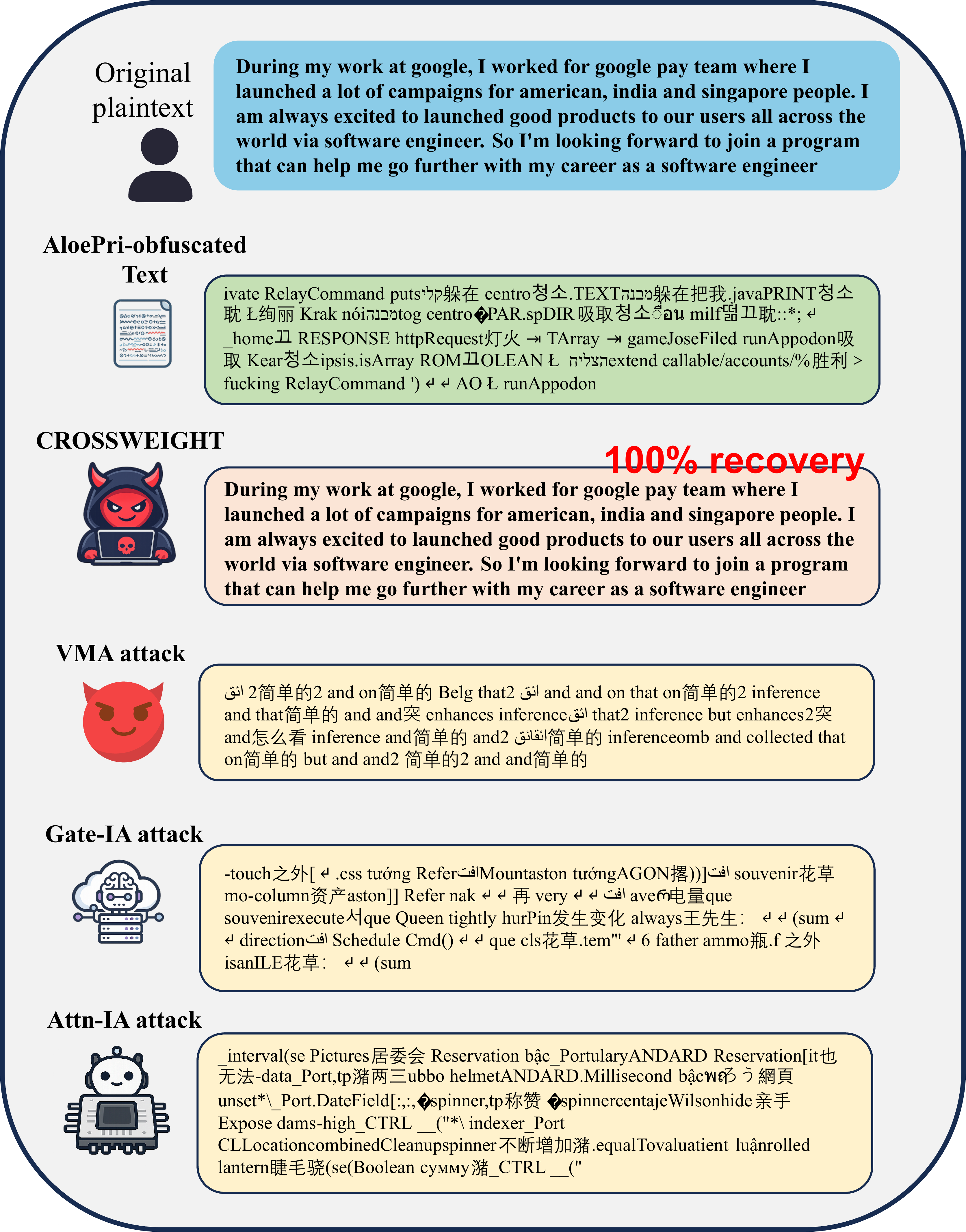}
    \caption{Qualitative example of text recovery attacks on AloePri.
    While existing attack methods fail to reconstruct the original text,
    \attack achieves exact recovery, demonstrating its effectiveness in
    exploiting the structural leakage of the transformed model.}
    \label{fig:attack_example}
\end{figure}

Figure~\ref{fig:attack_recovery} reports the layer-wise recovery of the FFN permutation $Z$, together with the corresponding recovery of $\Pi$ given the recovered $Z$. The proposed attack achieves consistently high recovery rates across Transformer layers on Llama3-8B, demonstrating its robustness to layer deviation. Figure~\ref{fig:attack_example} further presents a qualitative example of text recovery on AloePri. As shown, \attack exactly reconstructs the source text, whereas existing attack methods fail to recover the original content. This result further demonstrates the effectiveness of \attack in exploiting the privacy leakage of AloePri.

\vspace{-0.2in}
\paragraph{Additional results on Llama3-8B and Qwen3-0.6B.}
Tables~\ref{tab:results_llama3_8b} and~\ref{tab:results_06b} report additional
utility--privacy comparisons on Llama3-8B and Qwen3-0.6B, respectively.
The results exhibit trends consistent with those observed on Qwen3-1.7B.
On Llama3-8B, AloePri remains highly vulnerable to \attack, with a TTRSR of
$100\%$, while the proposed method reduces the TTRSR to $3.51\%$ and maintains
substantially better utility than the DP-based baselines and AloePri-Noise+.
In particular, the proposed method achieves a PPL of $8.84$, compared with
$13.56$ for AloePri and $11{,}679.06$ for AloePri-Noise+, while retaining
strong performance on MMLU, PIQA, and C-Eval.

A similar trend is observed on Qwen3-0.6B. The proposed method reduces the
\attack TTRSR from $100\%$ on AloePri to $24.39\%$, while preserving utility
close to the plaintext model, with a PPL of $20.54$ compared with $18.89$ for
plaintext. In contrast, increasing the perturbation strength in AloePri-Noise+
reduces the \attack TTRSR to $36.62\%$ but causes severe utility degradation,
with the PPL increasing to $239{,}604.21$. The proposed method also remains
robust against VMA, IA, and IMA, with TTRSRs of $0.29\%$, $0.45\%$, and
$0.00\%$, respectively. Overall, these results further confirm that the
proposed irreversible transformation provides a substantially improved
privacy--utility trade-off across different model scales and architectures.

\begin{figure}[h]
    \centering
    \color{black}
    \includegraphics[width=1\linewidth]{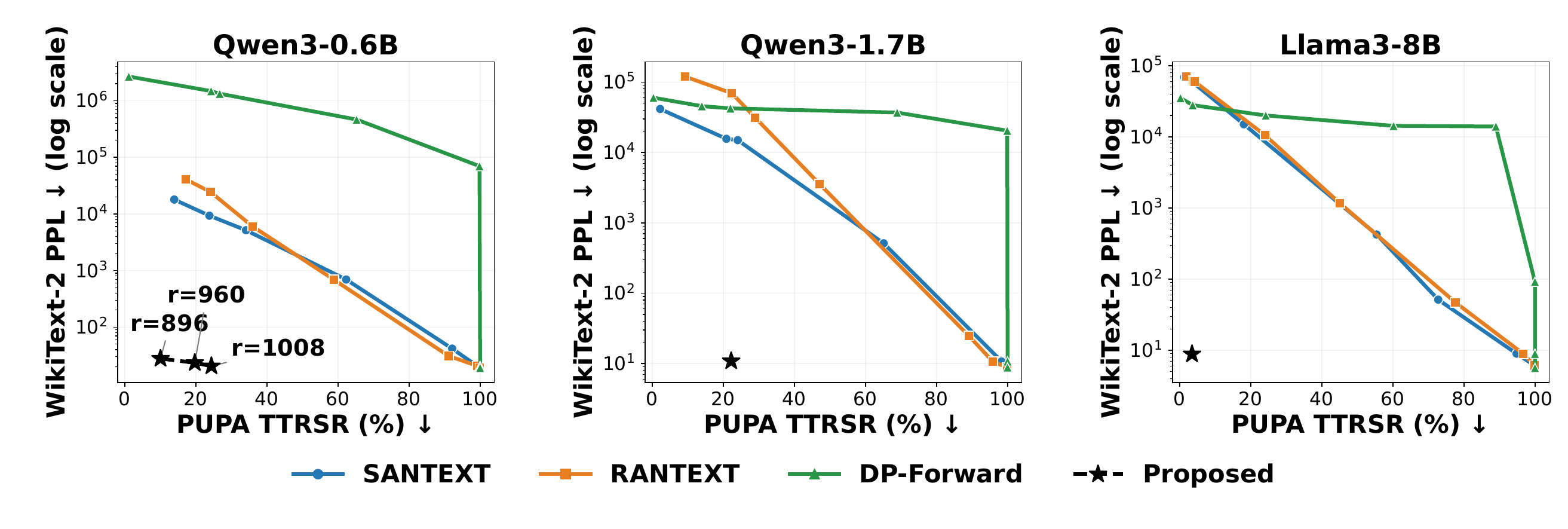}
    \caption{\color{black}Privacy–utility trade-off comparison with DP baselines across three LLMs.}
    \label{fig:dp_baseline}
\end{figure}

{\color{black}
\paragraph{Extended comparisons with DP baselines.} As shown in Fig. \ref{fig:dp_baseline}, we further evaluate the privacy–utility trade-off between WikiText-2 PPL and PUPA TTRSR by varying the configurations of three DP baselines. Across three LLMs, the proposed defense achieves a more favorable empirical privacy–utility trade-off, maintaining substantially lower TTRSR while preserving competitive utility. These results provide stronger empirical evidence of the effectiveness of our defense compared with existing DP-based approaches.}

{\color{black}
\section{Additional Attacks Targeting the Proposed Irreversible Transformation}
\label{app:adaptive_attack}

\subsection{Token frequency attack}

\paragraph{Token Frequency Attacks.}
Following AloePri~\citep{aloepri2026}, we evaluate two
frequency-based attacks: Token Frequency Matching Attack (TFMA)
and Substitution Deciphering Attack (SDA) \citep{kambhatla2023decipherment}. Both attacks aim to
recover the original tokens from transformed token indices
by exploiting token frequency patterns learned from prior data.

Specifically, TFMA estimates token frequencies from a prior
dataset and matches them with the frequencies of observed
transformed token indices to infer the original tokens.
SDA further exploits token repetition patterns through
recurrence encoding, which replaces each distinct transformed
token index with an integer representing its frequency rank.
A GPT-2-based causal language model is trained on paired
original and transformed token sequences to learn these
patterns and reconstruct the original text from unseen
transformed sequences.

We consider two settings based on the attacker's prior
knowledge: \textit{Domain-aware}, where the attacker uses
MedDialog \citep{chen2020meddialog} as prior data to recover private prompts from
Huatuo26M-Lite \citep{wang2025huatuo}, and \textit{Distribution-aware}, where
the attacker uses a separate subset of Huatuo26M-Lite 
that follows the same distribution as the target data.
We evaluate these attacks against our proposed defense
on Qwen3-0.6B, Qwen3-1.7B (which share the same tokenizer),
and Llama3-8B. As shown in Table~\ref{tab:frequency_attack},
both attacks achieve low recovery performance, even in the
distribution-aware setting, and remain less effective than
\attack.

\begin{table}[t]
    \centering
    \color{black}
    \caption{Performance of token frequency attacks against
    the proposed defense under different prior knowledge settings.
    All results are reported in percentage (\%).}
    \label{tab:frequency_attack}
    \small
    \setlength{\tabcolsep}{5pt}
    \begin{tabular}{llccc}
        \toprule
        \textbf{Target Model} &
        \textbf{Prior Dataset} &
        \textbf{TFMA Top-1} &
        \textbf{TFMA Top-10} &
        \textbf{SDA BLEU-4} \\
        \midrule
        \multirow{2}{*}{Qwen3-0.6B / 1.7B}
        & MedDialog & 0.0468 & 0.3513 & 0.9439 \\
        & Huatuo    & 0.4684 & 2.8337 & 4.0210 \\
        \midrule
        \multirow{2}{*}{Llama3-8B}
        & MedDialog & 0.1743 & 1.0750 & 1.0671 \\
        & Huatuo    & 1.5398 & 8.9773 & 3.7134 \\
        \bottomrule
    \end{tabular}
\end{table}

\subsection{Adaptive Joint-Estimation Attack}

We further investigate an adaptive attack specifically tailored
to the proposed low-rank transformation mechanism.
Unlike \attack, which relies on the exact
cancellation of compatible transformation pairs, this attack
explicitly accounts for the unknown low-rank transformations
and jointly estimates the secret permutations and transformation
matrices.

\paragraph{Attack formulation.}
Under the known-reference-model threat model, the adversary
has access to both the plaintext and transformed model weights.
We construct two cross-weight compositions:
\begin{equation}
\begin{aligned}
C &:= \widetilde{W}_e\widetilde{W}_g
   = \Pi W_e K_1 W_g Z, \qquad
B := \widetilde{W}_d\widetilde{W}_u
   = Z^{-1}H^{-1}W_d K_2 W_u HZ,
\end{aligned}
\label{eq:adaptive_composition}
\end{equation}
where $K_1=\check{P}_e\check{Q}_g$ and
$K_2=\check{P}_d\check{Q}_u$ are unknown low-rank
matrices satisfying
$\operatorname{rank}(K_1),\operatorname{rank}(K_2)
\leq r<d$.
The attacker aims to recover the vocabulary permutation
$\Pi$ by jointly estimating $\Pi,Z,K_1,K_2$, and $H$:
\begin{equation}
\begin{aligned}
\min_{\Pi,Z,K_1,K_2,H}\quad
&\|C-\Pi W_eK_1W_gZ\|_F^2
+\lambda\|B-Z^{-1}H^{-1}W_dK_2W_uHZ\|_F^2,\\
\text{s.t.}\quad
&\Pi\in\mathcal{P}_n,\quad Z\in\mathcal{P}_m, \qquad
\operatorname{rank}(K_1),\operatorname{rank}(K_2)\leq r,\qquad
H\in\mathcal{D}_m,
\end{aligned}
\label{eq:adaptive_joint}
\end{equation}
where $\mathcal{P}_n$ and $\mathcal{P}_m$ denote
the sets of permutation matrices, and $\mathcal{D}_m$
denotes the set of invertible diagonal matrices.

\paragraph{Gradient-based optimization.}
To enable gradient-based optimization while enforcing
the low-rank constraints, we parameterize
$K_i=U_iV_i^\top$, where
$U_i,V_i\in\mathbb{R}^{d\times r}$.
This parameterization guarantees
$\operatorname{rank}(K_i)\leq r$ by construction,
without requiring explicit rank constraints
during optimization.
We relax the discrete permutations using
\begin{equation}
\Pi_\tau = \operatorname{Sinkhorn}(A_\Pi/\tau), \qquad
Z_\tau = \operatorname{Sinkhorn}(A_Z/\tau),
\end{equation}
where $\tau$ denotes the temperature parameter.
Since the Sinkhorn-relaxed matrix $Z_\tau$ is not
necessarily invertible, directly using the original
cross-weight relation would require a potentially
unstable matrix inversion. Instead, left-multiplying
the original relation by $HZ$ yields
$HZB=W_dK_2W_uHZ$, which is equivalent when
$H$ is invertible and $Z$ is a permutation matrix.
We use this inverse-free relation to construct a
differentiable surrogate loss by replacing $Z$
with $Z_\tau$,
the resulting differentiable objective is
\begin{equation}
\begin{aligned}
\mathcal{L}_{\mathrm{joint}}
={}&
\frac{
\|C-\Pi_\tau W_eU_1V_1^\top W_gZ_\tau\|_F^2
}{
\|C\|_F^2+\epsilon
}
+\lambda
\frac{
\|HZ_\tau B-W_dU_2V_2^\top W_uHZ_\tau\|_F^2
}{
\|HZ_\tau B\|_F^2+\epsilon
}
+\beta\mathcal{R}_{\mathrm{perm}}
+\gamma\mathcal{R}_{H},
\end{aligned}
\label{eq:adaptive_loss}
\end{equation}
where the regularization terms are defined as
\begin{equation}
\begin{aligned}
\mathcal{R}_{\mathrm{perm}}
&=
2-\frac{\|\Pi_\tau\|_F^2}{n}
-\frac{\|Z_\tau\|_F^2}{m},\qquad
\mathcal{R}_{H}
=
\frac{1}{m}\sum_{i=1}^{m}
\left(\log |h_i|\right)^2,
\end{aligned}
\end{equation}
with $H=\operatorname{Diag}(h_1,\ldots,h_m)$
and $h_i\neq 0$.
The permutation regularizer encourages the relaxed
doubly stochastic matrices to approach permutation
matrices without expensive matrix orthogonality
penalties. The diagonal regularizer prevents
degenerate solutions caused by vanishing or
unbounded scaling factors in $H$.
We jointly optimize the relaxed permutations,
low-rank factors, and diagonal scaling using Adam
with temperature annealing. Finally, the recovered
vocabulary permutation is discretized to evaluate
token recovery accuracy.

\paragraph{Experimental results.}
We evaluate the adaptive joint-estimation attack across all layers of Qwen3-0.6B, Qwen3-1.7B, and Llama3-8B, and report the best recovery rate across layers for each model. In our implementation, we initialize the diagonal scaling matrix as $H=I_m$ and the low-rank factors such that $K_i = U_iV_i^\top = \operatorname{Diag}(I_r, 0)$ for $i\in\{1,2\}$. Due to the $\mathcal{O}(n^2)$ memory complexity of dense Sinkhorn relaxation over the full vocabulary, we conduct the joint-estimation experiments on randomly sampled subsets of $n'=4,096$ vocabulary tokens. Note that restricting matching to a known 4,096-token subset grants the adversary a strong prior (knowing the exact candidate pool of ground-truth tokens), which substantially reduces the search space compared to full-vocabulary recovery. For a fair comparison, we evaluate \textsc{CrossWeight} under both the full-vocabulary setting and the identical 4,096-token subset setting. The results are summarized in Table~\ref{tab:adaptive_attack}.

\begin{table}[t]
    \centering
    \color{black}
    \caption{Vocabulary permutation recovery rates (\%) of \textsc{CrossWeight} and the adaptive joint-estimation attack. The subset experiments use 4,096 randomly sampled vocabulary tokens. Numbers in parentheses indicate the number of correctly recovered tokens.}
    \label{tab:adaptive_attack}
    \small
    \setlength{\tabcolsep}{7pt}
    \renewcommand{\arraystretch}{1.15}
    \begin{tabular}{lccc}
        \toprule
        \textbf{Model}
        & \makecell[c]{\textbf{\textsc{CrossWeight}}\\ \textbf{Full vocab.}}
        & \makecell[c]{\textbf{\textsc{CrossWeight}}\\ \textbf{4,096 tokens}}
        & \makecell[c]{\textbf{Joint Estimation}\\ \textbf{4,096 tokens}} \\
        \midrule
        Qwen3-0.6B & 15.03 & 16.46 (674) & 0.00 (0) \\
        Qwen3-1.7B & 11.06 & 12.13 (497) & 0.02 (1) \\
        Llama3-8B  & 0.80  & 0.20 (8)    & 0.00 (0) \\
        \bottomrule
    \end{tabular}
\end{table}

As shown in Table~\ref{tab:adaptive_attack}, \textsc{CrossWeight} achieves full-vocabulary permutation recovery rates of 15.03\%, 11.06\%, and 0.80\% on Qwen3-0.6B, Qwen3-1.7B, and Llama3-8B, respectively, and 16.46\%, 12.13\%, and 0.20\% on the 4,096-token subsets. In contrast, the adaptive joint-estimation attack recovers zero tokens on Qwen3-0.6B and Llama3-8B, and only a single token (0.02\%) on Qwen3-1.7B, performing near the level of random guessing ($1/4096 \approx 0.024\%$).

These results demonstrate that explicitly accounting for the unknown low-rank transformations via joint gradient-based estimation does not improve permutation recovery over \textsc{CrossWeight} under the evaluated settings. Although the adaptive attack jointly exploits two cross-weight compositions and directly optimizes the vocabulary permutation, the additional unknown low-rank factors introduce a challenging non-convex optimization problem. Overall, these findings provide empirical evidence of our defense's resistance to this tailored adaptive attack, while leaving the exploration of stronger optimization strategies or alternative adaptive attacks to future work.

\subsection{Adaptive Direct Weight Comparison Attack}
\label{app:adaptive_direct_matching}

\noindent\textbf{Attack Formulation.}
We further investigate an adaptive attack that directly compares the deployed and plaintext model weights without relying on the cross-weight cancellation exploited by \attack.
Under the known-reference-model setting, the attacker observes the transformed embedding matrix
$\tilde{W}_e=\Pi W_e\check{P}_e$ and knows the plaintext embedding matrix $W_e$.
Since the low-rank transformations are initialized with
$\check{P}^{(0)}=B=[I_r;0]$ and trained with lightweight fine-tuning, the learned $\check{P}_e$ may remain close to $B$.
Consequently, $\tilde{W}_e$ may retain substantial coordinate alignment with the truncated plaintext embeddings $W_eB$.

The attacker exploits this alignment by directly matching the rows of $\tilde{W}_e$ against those of $W_eB$.
Specifically, the candidate correspondence for transformed token $a$ is obtained as
\begin{equation}
    \hat{\pi}(a)
    =\arg\min_{i\in[n]}
    d\big((\tilde{W}_e)_{a,:},(W_eB)_{i,:}\big),
\end{equation}
where $d(\cdot,\cdot)$ denotes the row-wise matching distance.
Unlike \attack, this attack does not require recovering the FFN permutation $Z$ or composing transformed weights.

\noindent\textbf{Random Orthogonal Initialization.}
The identity-aligned initialization is an implementation choice rather than an essential requirement of our low-rank framework.
We therefore evaluate random orthogonal initialization,
$\check{P}^{(0)}=BR$ and $\check{Q}^{(0)}=R^\top B^\top$,
where $R\in\mathbb{R}^{r\times r}$ is a secret random orthogonal matrix.
Since $RR^\top=I_r$, this initialization preserves the same initial low-rank projection while removing the direct coordinate alignment exploited by the attacker.

\noindent\textbf{Post-training Basis Rotation.}
We further examine the inherent basis equivalence of already-trained low-rank transformations.
For any trained pair $(\check{P},\check{Q})$, applying
\begin{equation}
    \check{P}'=\check{P}R,\qquad
    \check{Q}'=R^\top\check{Q}
\end{equation}
preserves the exact composition
$\check{P}'\check{Q}'=\check{P}\check{Q}$.
This reparameterization can be applied directly to trained adapters without retraining.
We evaluate this property by consistently rotating the coupled transformations before deployment.

\begin{table}[t]
\centering
\color{black}
\caption{Effect of initialization and basis rotation on Qwen3-1.7B. Direct Comparison reports vocabulary permutation recovery accuracy (\%).}
\label{tab:adaptive_direct_matching}
\small
\setlength{\tabcolsep}{4pt}
\begin{tabular}{@{}lcccccc@{}}
\toprule
Configuration
& PPL $\downarrow$
& MMLU $\uparrow$
& PIQA $\uparrow$
& C-Eval $\uparrow$
& \makecell{\attack\\TTRSR $\downarrow$}
& \makecell{Direct\\Comparison $\downarrow$} \\
\midrule
Identity Init.
& 10.85 & 54.84 & 73.12 & 56.39 & 22.24 & 98.56 \\
Random Orth. Init.
& 10.77 & 54.75 & 72.80 & 56.46 & 22.61 & \textbf{0.00} \\
Identity Init. + Basis Rotation
& 10.85 & 54.84 & 73.12 & 56.39 & 22.24 & \textbf{0.00} \\
\bottomrule
\end{tabular}
\end{table}

\noindent\textbf{Experimental Results.}
As shown in Table~\ref{tab:adaptive_direct_matching}, direct weight comparison recovers $98.56\%$ of the vocabulary permutation under identity initialization, confirming the potential leakage caused by coordinate alignment.
In contrast, random orthogonal initialization reduces the recovery rate to $0.00\%$ while maintaining comparable model utility and resistance to \attack.

Furthermore, applying basis rotation directly to the identity-initialized, trained adapters also reduces recovery to $0.00\%$, while leaving the original utility metrics and recovery results against \attack, VMA, IA, and IMA unchanged.
Similar observations are obtained on Qwen3-0.6B and Llama3-8B.

These results highlight the role of basis selection in the privacy of low-rank transformations. While identity-aligned initialization leaves exploitable coordinate correspondence with plaintext weights, random orthogonal initialization or post-training basis rotation effectively disrupts this correspondence without sacrificing model utility or resistance to existing attacks.
}

\end{document}